%% file: paper.tex
\documentclass[11pt]{article}
\usepackage[T1]{fontenc}
\usepackage{lmodern}
\usepackage[letterpaper,margin=1in]{geometry}
\usepackage{amsmath,amssymb,amsthm,mathtools}
\usepackage{microtype}
\usepackage{booktabs}
\usepackage{graphicx}
\usepackage{float}
\usepackage{placeins}
\usepackage[round,authoryear,sort]{natbib}
\setcitestyle{aysep={}}

\usepackage[hidelinks]{hyperref}
\usepackage{authblk}
\usepackage{orcidlink}
\hypersetup{
    pdftitle={The information cost of generalization in quantum learning of cyclic thresholds},
    pdfauthor={Bikram Khanal and Pablo Rivas},
    pdfsubject={Quantum Machine Learning and Generalization},
    pdfkeywords={Quantum Machine Learning, Generalization,
        Information Theory, Rate-Distortion Theory,
        Cyclic Thresholds}
}
\allowdisplaybreaks[2]
\AtBeginDocument{%
  \setlength{\abovedisplayskip}{8pt plus 2pt minus 2pt}%
  \setlength{\belowdisplayskip}{8pt plus 2pt minus 2pt}%
  \setlength{\abovedisplayshortskip}{4pt plus 2pt minus 1pt}%
  \setlength{\belowdisplayshortskip}{4pt plus 2pt minus 1pt}%
}

\newtheoremstyle{plainc}{5pt plus 2pt minus 1pt}{5pt plus 2pt minus 1pt}{\itshape}{}{\bfseries}{.}{.5em}{}
\newtheoremstyle{defc}{5pt plus 2pt minus 1pt}{5pt plus 2pt minus 1pt}{\normalfont}{}{\bfseries}{.}{.5em}{}
\newtheoremstyle{remc}{5pt plus 2pt minus 1pt}{5pt plus 2pt minus 1pt}{\normalfont}{}{\itshape}{.}{.5em}{}

\theoremstyle{plainc}
\newtheorem{mainthm}{Theorem}

\theoremstyle{defc}

\theoremstyle{plainc}
\newtheorem{theorem}{Theorem}[section]
\newtheorem{lemma}[theorem]{Lemma}
\newtheorem{proposition}[theorem]{Proposition}
\newtheorem{corollary}[theorem]{Corollary}
\theoremstyle{defc}

\newtheorem{assumption}[theorem]{Assumption}

\theoremstyle{remc}
\newtheorem{remark}[theorem]{Remark}
\numberwithin{equation}{section}

\newcommand{\E}{\mathbb E}
\newcommand{\Prob}{\mathbb P}
\newcommand{\KL}{\operatorname{KL}}

\newcommand{\TV}{\operatorname{TV}}
\newcommand{\Unif}{\operatorname{Unif}}
\newcommand{\Var}{\operatorname{Var}}
\newcommand{\negl}{\operatorname{negl}}
\newcommand{\sech}{\operatorname{sech}}

\title{The Information Cost of Generalization\\
in Quantum Learning of Cyclic Thresholds}

\author[1]{Bikram Khanal\,\orcidlink{0000-0003-2292-520X}}
\author[2]{Pablo Rivas\,\orcidlink{0000-0002-8690-0987}}

\affil[1]{Independent Researcher, Rivas AI Lab\\
3399 North Road, Poughkeepsie, NY 12601, USA\\
\href{mailto:khanal@rivas.ai}{\texttt{khanal@rivas.ai}}}

\affil[2]{Department of Computing Technology\\
School of Computer Science and Mathematics\\
Marist University\\
3399 North Road, Poughkeepsie, NY 12601, USA\\
\href{mailto:pablo.rivas@marist.edu}{\texttt{pablo.rivas@marist.edu}}}

\date{}
\begin{document}
\maketitle

\begin{abstract}
We determine the exact finite-sample information optimum for proper learners of noiseless cyclic thresholds on $2L$ points with uniform inputs, at a prescribed expected population risk. The information cost is the expected relative entropy of the prediction law to a uniform reference. As $m\to\infty$ with $L/m^2\to\infty$, the expected training--test gap and the excess cost over a predictor that knows the target both decrease as $m^{-2}$ at fixed error, with explicit leading coefficients. If the error budget $\varepsilon_m$ also vanishes, with $m\varepsilon_m\to\infty$, training and test errors vanish together and the excess cost tends to zero. At fixed error and fixed flip probability below one half, the inverse-square excess cost persists under independent label flips, with a constant no smaller. At fixed error, a calibrated midpoint rule shares the leading coefficients as $L\to\infty$, so the exact solution also provides a benchmark for simpler rules. For the discrete-logarithm encoding of Liu, Arunachalam and Temme with $m$ examples, we construct a quantum learner whose expected test error, including decoding failures, is at most a prescribed budget between $8/m$ and $1/4$. Its information cost is within any tolerance $\zeta$ of the minimax optimum for proper learners, and its expected training--test gap in exponent coordinates is within $\sqrt{2\zeta}+\zeta$ of that of the optimal rule. A classical simulation at $p=131$ resolves the excess cost to about one percent and separates the optimal rule from the midpoint.
\end{abstract}


\section{Introduction}\label{sec:intro}

Quantum machine learning seeks learning tasks on which quantum computation helps \citep{Bia17,AW17,SK22}. A rigorous example, following the cryptographic separation of \citet{SG04}, is the encoded cyclic-threshold problem of \citet{LAT21}. Its examples are classical, but recovering their input coordinates is a discrete-logarithm problem, so a quantum learner can predict accurately while efficient classical learners are believed to do no better than chance on average over instances and targets (Appendix~\ref{sec:classical-side}). Such results establish that accurate prediction is feasible. They leave open how a quantum learner generalizes from a finite sample: how much information it must extract from its data to reach a given accuracy, and how its training and test errors then compare. Generalization in quantum models has been studied through circuit capacity and overfitting \citep{Car22,PS23, KRSSQR24}, information in quantum representations \citep{BPP21}, and margins \citep{HP25}. We instead answer both questions for proper learners in a problem where the quantum advantage is proved under the discrete-logarithm assumption. For the statistical optimum, we obtain the information cost exactly and the training--test gap to leading order; for an efficient quantum learner, we obtain both within a prescribed tolerance.

A finite training sample can leave many predictors consistent with every observed label although they disagree on new inputs \citep{Val84,VC71}. The desired test error is part of the problem: without it, a predictor can have zero expected generalization gap simply by ignoring its data. Information-based analyses relate the gap to sample dependence \citep{XR17,SZ20}; here we determine the minimum information cost at the required accuracy and calculate the optimal learner's expected training--test gap to leading order. We measure information by the concentration of the prediction law relative to a uniform reference over hypotheses. A predictor that knows the target must already favor accurate hypotheses to achieve error below chance, and a learner must reach the same accuracy while the target remains uncertain. To isolate the cost of this uncertainty, we minimize the expected relative entropy for both procedures at the same expected test error. The difference of the two minima is the additional information needed because the target must be learned from finite data.

We solve the statistical problem for noiseless cyclic thresholds on a cycle of $2L$ positions with uniformly sampled inputs. Each training record leaves an arc of possible target boundaries, which restricts how accurately a proper learner can predict. We determine the full finite-sample tradeoff between information and error and identify its optimizer. On sufficiently fine growing grids, the minimum expected test error is of order $m^{-1}$ (Proposition~\ref{prop:exact-optimum}), whereas the excess information cost at a fixed larger error is of order $m^{-2}$ (Theorem~\ref{mthm:law}). The coefficient of this smaller correction comes from the posterior variance, and we bound the finite-sample remainder explicitly.

We also treat learners whose prediction error tends to zero, controlling the analysis uniformly as the required test error $\varepsilon_m$ decreases. If $\varepsilon_m\to0$, $m\varepsilon_m\to\infty$ and $L/m^2\to\infty$, the expected training and test errors vanish together and their signed difference is negligible relative to either error (Theorem~\ref{mthm:sharp-generalization}). The additional information cost of learning tends to zero as well, while the total cost grows, since greater accuracy requires a more concentrated law even when the target is known. More data remove the additional cost of target uncertainty without removing the information needed for accurate prediction itself.

The inverse-square penalty is not tied to noiseless labels. We give localization conditions under which, at fixed error and in other symmetric observation models, the penalty is asymptotic to half the squared cost slope times the expected posterior variance, and we verify them when labels are flipped independently. The rate is unchanged, and the constant is nondecreasing in the flip rate.

Our quantum result is a learner that approaches the minimum over learners (Theorem~\ref{mthm:quantum}). It combines verified discrete-logarithm decoding with a finite-precision sampler and an independent calibration step. For $m$ training examples, any rational error budget $\varepsilon$ between $8/m$ and $1/4$ and any rational tolerance $\zeta>0$, the learner uses only classical examples and runs in expected polynomial time. Its expected operational test error is at most $\varepsilon$, its expected information cost is within $\zeta$ of the minimax optimum for proper learners at every target, and its expected training--test gap in exponent coordinates is within $\sqrt{2\zeta}+\zeta$ of that of the optimal rule. Decoding failures, calibration failures and finite sampling precision are charged to these budgets. Gate errors are tolerated up to a total of $2^{-11}$ per decoding run, and attainment needs no hardness assumption. Quantum decoding provides access to the coordinates and leaves the underlying prediction task unchanged. The new quantum result is attainment of this statistical benchmark, not a new classical--quantum separation.

Our analysis builds on rate-distortion theory \citep{Sha59} and its remote form \citep{DT62,Wit80,KV16}, which studies reproduction from an indirect observation, and on its formulations in Bayesian and minimax learning \citep{HMKS21,XR22,HKS23}. Dropping the conditional-information subtraction in \citet[Theorem~H.1]{HMKS21} gives a coarse $O(m^{-1})$ upper bound in our model (Appendix~\ref{sec:exact}); we evaluate the risk-matched optimum and obtain its sharp smaller correction. We also use the established Gibbs variational identity. Exact generalization identities for the Gibbs algorithm \citep{ABTRW21,ABTRW24} cover this learner through a data-dependent regularizer but do not by themselves evaluate its gap, which we compute directly. The new work lies in the finite-sample evaluation, the uniform extension to decreasing error, the posterior localization conditions needed for the variance calculation, and the accounting that carries the benchmark through quantum decoding.

An exact optimum also provides a reference for simpler learners. On the continuous circle obtained as $L\to\infty$, at fixed error, we show that a calibrated noisy midpoint shares the leading information penalty and expected gap, and in our finite comparisons the exact optimum certifies this simple rule to within $0.02\%$ of the optimal cost. We also evaluate the quantum learner in classical simulation, from the decoding circuits to the assembled learner, and resolve the information penalty at a precision that separates the optimizer from the midpoint rule.

Section~\ref{sec:setup-body} introduces the encoded problem, the information cost and the exact optimum. Section~\ref{sec:penalty-body} states the two statistical theorems and the label-noise extension. Section~\ref{sec:attain-body} constructs the classical and quantum learners. Section~\ref{sec:floor} reports numerical results, Section~\ref{sec:related} discusses related work and scope, and Section~\ref{sec:conclusion} concludes. Proofs are in the appendices.

\section{Problem setting and exact optimum}\label{sec:generalization-body}\label{sec:setup-body}\label{sec:ceiling}

\subsection{The encoded learning problem}

We consider the learning problem of \citet{LAT21}. Fix a prime $p\ge5$ and a public primitive root $g$, and let $M=p-1=2L$. A target $s\in\mathbb Z_M$ labels an input $x=g^z\bmod p$ according to whether its exponent $z$ lies in the half-cycle starting at $s$, and the learner receives classical examples $(x,y)$ with uniform inputs. In exponent coordinates the concept is a threshold on a cycle. In the given coordinates it has no visible structure, because reading $z$ from $x$ is a discrete-logarithm problem. A quantum learner decodes training and test inputs with Shor's algorithm \citep{Sho97} and predicts in exponent coordinates \citep{LAT21,SG04}, whereas efficient classical learners do no better than chance on average over instances and targets under the discrete-logarithm assumption \citep{BM84,LAT21}. The averaged form of this obstruction that we use is stated in Appendix~\ref{sec:classical-side}. The map $z\mapsto g^z$ is a bijection, so it preserves prediction risks and the information cost of a prediction law. We therefore analyze learning in exponent coordinates and return to decoding, with its failures and finite precision, in Section~\ref{sec:attain-body}.

\subsection{Learning in exponent coordinates}

\begin{figure}[htbp]
\centering
\includegraphics[width=0.94\linewidth]{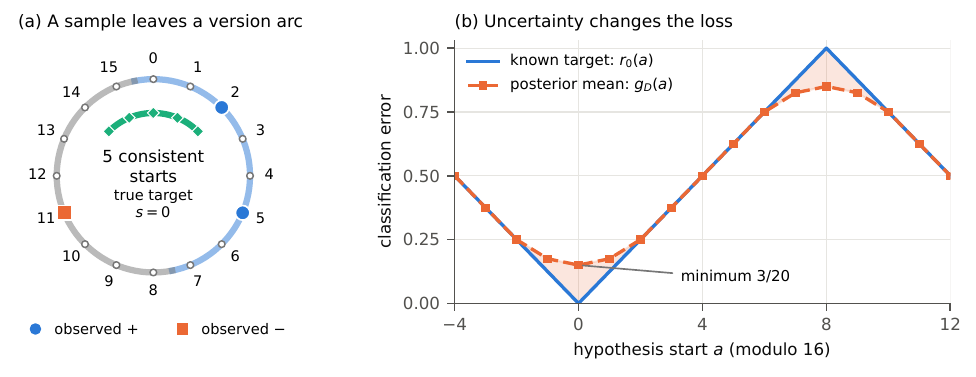}
\caption{Consistent starts after three labels. The true positive interval is $\{0,\ldots,7\}$ on a cycle of sixteen positions. The observations $(2,+)$, $(5,+)$ and $(11,-)$ leave five consistent starts, $\{-2,-1,0,1,2\}$ modulo sixteen. The average of their population-error curves is the learner's posterior loss, whose minimum is $3/20$ at start zero. A guarantee for the procedure further requires an average over all records and a proof at every target.}
\label{fig:version-arc}
\end{figure}

Consider first sixteen positions on a cycle and a target that labels eight consecutive positions positively. Figure~\ref{fig:version-arc} shows three labeled inputs, which leave five possible starts for the positive interval. Each of these thresholds fits the training data, but their predictions differ on unobserved inputs. The learner therefore retains a set of possible targets and chooses its prediction law from the uncertainty left by the record.

In general there are $M=2L$ positions, with $L\ge2$, and the thresholds are $c_s(z)=\mathbf1\{(z-s)\bmod M<L\}$. The training record $D=((X_i,Y_i))_{i=1}^m$ consists of independent uniform inputs in $\mathbb Z_M$, which are the exponents of the encoded inputs $g^{X_i}\bmod p$, and of noiseless labels $Y_i=c_s(X_i)$ from a fixed unknown target $s$. We restrict attention to proper learners, which select a law $Q_D$ over this threshold family. Moving a start by circular distance $d_M(a,s)$ changes $2d_M(a,s)$ labels, so the population and empirical losses are
\begin{equation}\label{eq:body-risks}
 r_s(a)=\frac{d_M(a,s)}L,
 \qquad \widehat r_D(a)=\frac1m\sum_{i=1}^m\mathbf1\{c_a(X_i)\ne Y_i\}.
\end{equation}
Both losses are extended linearly to laws, so that the risk of a law is an average over a threshold drawn from it. The expected population risk, or expected test error, is $R_s(Q)=\E_{D\mid s}r_s(Q_D)$, and the expected signed generalization gap, also called the training--test gap, is $\overline G_s(Q)=R_s(Q)-\E_{D\mid s}\widehat r_D(Q_D)$. All expectations include the randomness used to select the law. The target $s$ is kept fixed whenever i.i.d.\ generalization bounds are applied, because a mixture over targets would not be an i.i.d.\ sampling experiment.

The information cost is defined relative to the uniform law $P$ over the thresholds as $K_s(Q)=\E_{D\mid s}\KL(Q_D\Vert P)$, with natural logarithms. The realized charge is $\log M-H(Q_D)$ nats, where $H$ is the Shannon entropy. We thus charge the concentration of the prediction law, rather than data storage or the release of a repeatedly queryable sampler. Classical PAC-Bayes and information bounds relate such costs to generalization \citep{McA99,XR17,Alq24} and can guide learning objectives \citep{DR17}. Here we compute the constrained population-risk optimum directly and use the fixed-target information bound of Appendix~\ref{sec:generalization-proof} to place its actual gap in context.

\subsection{The exact optimum and the information penalty}

Let $\mathcal C_m(\varepsilon)$ denote the least worst-target expected cost among proper learners with $R_s\le\varepsilon$ at every target, and let $\kappa_M(\varepsilon)$ denote the corresponding least cost when the target is known. The known-target predictor is called the oracle. The difference
\begin{equation}\label{eq:body-price}
 \Pi_m(\varepsilon)=\mathcal C_m(\varepsilon)-\kappa_M(\varepsilon)
\end{equation}
compares the two information costs at the same prediction error. We call $\Pi_m$ the information penalty. It is the excess, or additional, cost of learning the target, and it is distinct from a generalization gap, which compares two risks.

Not every risk is feasible. The uniform law has zero cost and risk $1/2$. At the other extreme, the labels leave an arc $V(D)$ of $N$ consistent starts, called the consistent arc or version arc, and selecting uniformly from its one or two medians minimizes the worst-target expected risk while fitting every training label. The resulting error floor is denoted by $\underline\varepsilon_{m,L}$; it lies within $1/(2L)$ of $1/[2(m+1)]$. Above the floor, information can be saved by randomizing more broadly. The exact floor, its information cost and the full finite-sample curve are given in Appendix~\ref{sec:exact}.

To derive the curve, we average the population loss over the targets consistent with the record, under a uniform prior on the target $S$, which gives $g_D(a)=\E[r_S(a)\mid D]$. Rotation symmetry turns this posterior calculation into the worst-target optimum, because averaging a learner over rotations cannot increase its worst-target risk or cost and gives equal performance at every target. At an interior feasible risk the optimal rule is
\begin{equation}\label{eq:body-exact-rule}
 Q_D^*(a)=\frac{e^{-\lambda_m g_D(a)}}{\sum_b e^{-\lambda_m g_D(b)}},
 \qquad R_s(Q^*)=\varepsilon.
\end{equation}
The common multiplier $\lambda_m$ is chosen to satisfy the risk constraint. This Gibbs law balances the posterior population loss against its KL cost, as in loss-based belief updating \citep{BHW16}; the empirical loss in its place would define a different learner. Exact optimality is proved in Appendix~\ref{app:proofs-exact} by combining the Gibbs identity with the distribution of the consistent arc (Proposition~\ref{prop:exact-optimum}).

\begin{figure}[htbp]
\centering
\includegraphics[width=0.9\linewidth]{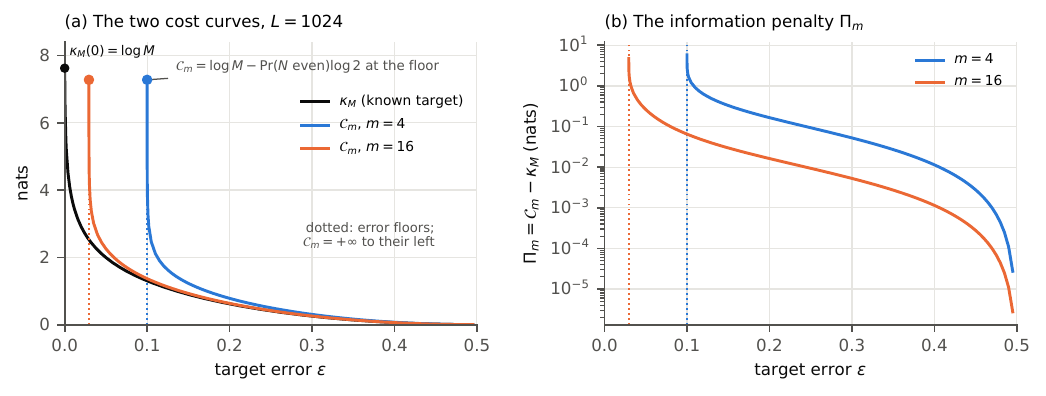}
\caption{Information cost as a function of the prediction error. Exact finite-sum costs at $L=1024$ for $m=4,16$ examples and for a known target. The learner's curve starts at a positive error floor, below which the constraint is infeasible. Panel (b) shows the additional cost $\Pi_m$ of the learner at a common feasible risk. Both procedures use the same thresholds, input distribution and uniform reference.}
\label{fig:frontiers}
\end{figure}

Figure~\ref{fig:frontiers} compares the resulting cost curves. Finite data leave the learner a positive error floor, and wherever both procedures are feasible the vertical separation of the curves is the additional cost $\Pi_m$. The separation narrows as the number of examples grows. Its rate and coefficient are determined in the next section.

\section{Statistical results}\label{sec:penalty-body}

\subsection{Asymptotics of the information penalty}

We express the penalty through $\lambda_{\rm or}(\varepsilon)=-\kappa_M'(\varepsilon)$, the magnitude of the slope of the known-target cost curve. This slope measures the information needed for a marginal improvement in accuracy.

\begin{mainthm}[Information penalty of learning]\label{mthm:law}
At fixed $\varepsilon\in(0,1/2)$, as $m\to\infty$ and $L/m\to\infty$,
\begin{equation}\label{eq:body-penalty-law}
 \Pi_m(\varepsilon)\sim\frac{\lambda_{\rm or}(\varepsilon)^2}{4m^2}.
\end{equation}
Along joint sequences with $m\to\infty$, $L/m\to\infty$, $\varepsilon_m\to0$ and $m\varepsilon_m\to\infty$, the penalty is $\Pi_m(\varepsilon_m)\sim1/(4m^2\varepsilon_m^2)$. Here $\lambda_{\rm or}$ is computed on $\mathbb Z_M$; it tends to the continuous-circle multiplier $\lambda_\infty(\varepsilon)$ of Section~\ref{sec:localized-generalization} as $L\to\infty$.
\end{mainthm}

The information penalty is quadratic although the loss is linear in the displacement of the threshold. Once the consistent arc is centered, shifts of the target to either side change the linear portions of the loss in opposite directions, and averaging cancels these first-order changes. The remaining contribution depends on the posterior variance, whose normalized expectation is asymptotic to $1/(2m^2)$, and half this variance times the squared cost slope gives the coefficient in Theorem~\ref{mthm:law}.

To make this calculation rigorous, we control the corners of the circular distance and the contribution of unusually wide consistent arcs. The risks of the two procedures must also be matched, which generally requires different multipliers. In Appendix~\ref{app:sharp}, we bound the corner and tail errors and use curvature to control the change of multiplier. The constants are explicit, with $\Pi_m\le0.264/(m\varepsilon)^2$ when $L\ge4m$ and $8/m\le\varepsilon\le1/4$, so that the asymptotic coefficient can also be assessed at finite sample sizes (Theorem~\ref{thm:sharp-explicit}). Inverting the law gives the sample size needed for a prescribed penalty (Corollary~\ref{cor:samplesize}).

These bounds also identify the regime of the result. We use a growing domain because ambiguity disappears exponentially quickly on a fixed domain, and we stay sufficiently above the error floor because attaining that floor can cost order $\log L$ (Remark~\ref{sec:failure}). The result thus describes an information penalty at a prescribed risk, on the usual sample-complexity scale for thresholds \citep{HLW94,Han16}.

\subsection{The generalization gap}\label{sec:localized-generalization}

A uniform law has zero gap at risk $1/2$, so we pair the diminishing penalty with a decreasing risk budget and compute the expected empirical risk of the optimal learner as that budget decreases. By the continuous circle we mean the limit $L\to\infty$ at fixed $m$, in which starts and inputs are uniform on a circle of circumference two and the loss is the circular distance. We write $\lambda_\infty(\varepsilon)$ for its oracle multiplier, defined by $1/\lambda-1/(e^\lambda-1)=\varepsilon$.

\begin{mainthm}[Generalization at decreasing risk]\label{mthm:sharp-generalization}
For the optimizer in \eqref{eq:body-exact-rule}, at fixed $\varepsilon\in(0,1/2)$ and as $m,L\to\infty$,
\begin{equation}\label{eq:body-sharp-gap}
 \overline G_s(Q^*)=\frac{\lambda_\infty(\varepsilon)}{2m^2}
                    +O_\varepsilon(m^{-3}+L^{-1}).
\end{equation}
If $\varepsilon_m\to0$, $m\varepsilon_m\to\infty$ and $L/m^2\to\infty$, then at every target
\begin{equation}\label{eq:body-learning-limit}
 R_s(Q^*)=\varepsilon_m,\qquad
 \E\widehat r_D(Q_D^*)\sim\varepsilon_m,\qquad
 \overline G_s(Q^*)\sim\frac1{2m^2\varepsilon_m}.
\end{equation}
On the continuous circle the fixed-risk remainder is $O_\varepsilon(m^{-3})$.
\end{mainthm}

\begin{figure}[!t]
\centering
\includegraphics[width=\linewidth]{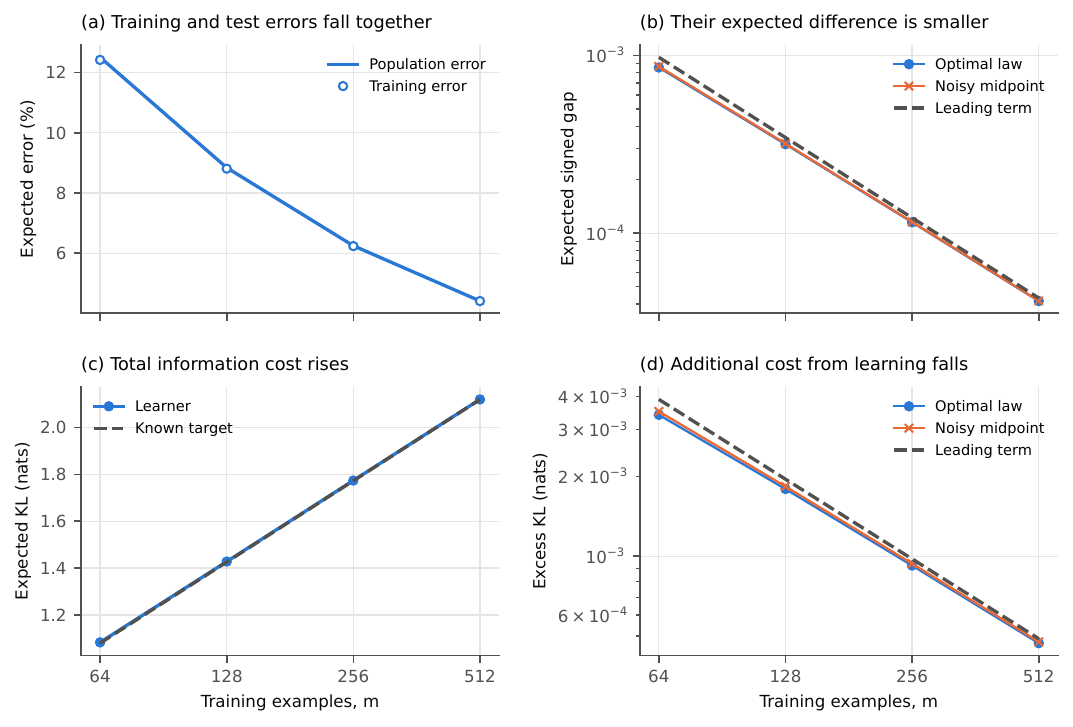}
\caption{Errors and information costs on the continuous circle at $\varepsilon_m=m^{-1/2}$, with each law calibrated to the same population risk. (a) Expected training and test errors, which decrease together; their difference is too small to see at this scale. (b) The expected signed gap, shown separately. (c) Total cost, which increases as accuracy improves. (d) Excess of the total cost over the known-target cost, which decreases. The noisy midpoint tracks the exact optimum in every panel; at fixed risk it shares both leading coefficients (Proposition~\ref{prop:midpoint}). Dashed curves in (b,d) are the asymptotic expressions, not fits. The finite-sample values are deterministic quadratures, with no Monte Carlo intervals; increasing the quadrature order from 64 to 96 changed the computed risks and costs by at most $2.3\times10^{-15}$.}
\label{fig:learning}
\end{figure}

Training and test risks thus vanish together, and their expected difference is smaller by a factor asymptotic to $1/[2(m\varepsilon_m)^2]$. For example, the choice $\varepsilon_m=m^{-1/2}$ gives a gap of order $m^{-3/2}$ and an additional information cost of order $m^{-1}$. Figure~\ref{fig:learning} shows these quantities together with the total information cost, which grows as prediction becomes more accurate even as the additional cost of learning the target vanishes. Numerically, the gap approaches its leading term from below: at $\varepsilon=1/4$, exact finite-grid sums with $L\ge16m$ give $0.85$, $0.92$, $0.96$ and $0.98$ of that term at $m=32$, $64$, $128$ and $256$.

The proof uses the extreme observations twice, since they determine both the consistent arc and the conditional distribution of the remaining training examples. This exposes a cancellation in the expected training loss that the generic information bound does not capture. The remainder is controlled uniformly as the multiplier grows (Appendix~\ref{app:sharp-generalization}), which permits decreasing risk, and the grid condition $L/m^2\to\infty$ transfers the continuous-circle calculation to the grid.

A simpler predictor is obtained on the continuous circle by adding exponential noise around the midpoint of the consistent interval and calibrating the resulting rule to the same fixed risk. This noisy midpoint shares both leading coefficients, and its finite-sample cost exceeds the optimum by exactly an expected KL divergence between the two laws (Proposition~\ref{prop:midpoint}). The exact optimum therefore gives a benchmark that certifies simple rules to this precision.

This comparison also motivates stability under approximate optimization. A feasible learner whose cost is within $\zeta$ of optimal inherits a generalization bound from the oracle-relative information cost (Corollary~\ref{cor:localized-generalization}). Under rotation-equivariant law selection and target-blind internal randomness a stronger stability estimate holds, which preserves the sharp gap at sufficiently small tolerance (Proposition~\ref{prop:stability}). Proposition~\ref{prop:confidence} gives the confidence consequence for the returned law.

\subsection{Posterior variance and localization}

The variance mechanism extends to other observation models with the same circular loss and rotation symmetry. Under the localization, tail and curvature conditions of Appendix~\ref{app:general}, the leading excess cost is again half the squared oracle slope times the expected posterior variance $\E v_D$, where $v_D$ is half the mean squared circular distance, in units of $L$, between two independent posterior draws. The need for such conditions is shown by a posterior concentrated at one target with a rare antipodal alternative (Appendix~\ref{sec:gp-notation}), whose variance is small while its coefficient differs from the local prediction. The conditions therefore require a short arc to capture the variance as well as the probability mass.

\paragraph{Independent label noise.} We verify these conditions in Appendix~\ref{app:label-noise}. At fixed flip rate $\eta\in(0,1/2)$ and fixed risk $\varepsilon\in(0,1/2)$, measured against the clean target, the penalty is asymptotic to $c(\eta)\lambda_{\rm or}^2/(2m^2)$ as $m\to\infty$ and $L/m\to\infty$ (Theorem~\ref{thm:noise}). The constant $c(\eta)$ is the expected posterior variance of a limiting marked Poisson walk; it is nondecreasing in $\eta$ and equals $1/2$ without noise. This extends the statistical penalty law; the quantum construction below uses noiseless labels.

\section{Efficient and quantum attainment}\label{sec:attain-body}

\subsection{Efficient sampling and calibration}

We construct a learner that approaches the optimum without enumerating all $M$ thresholds. The consistent arc permits direct evaluation of the loss of each proposed threshold, and rejection sampling with uniform proposals \citep{Dev86} then avoids a normalizing sum over a domain that may be exponentially large in its bit length.

The multiplier is again chosen with the help of rotation symmetry. Synthetic records labeled by target zero have the same risk distribution as records from any target, so calibration can be carried out independently of the actual training record. It proceeds by bisection, with margins for sampling and finite-precision error. For rational $0<\varepsilon\le1/4$, $\zeta>0$ and $m\varepsilon\ge8$, the construction uses exactly $m$ examples of the unknown target and achieves risk at most $\varepsilon$ and cost at most $\mathcal C_m(\varepsilon)+\zeta$ at every target. We prove in Appendix~\ref{app:attainment}, with explicit error accounting, that its expected runtime is polynomial in $\log L,m,1/\varepsilon,1/\zeta$ and the input bit lengths.

This is a polynomial-time attainment guarantee, not a practical runtime claim. With the parameters of Table~\ref{tab:calibration-parameters}, calibration uses at most $T N_{\rm cal}$ synthetic records of $m$ examples each, and each sampled action requires at most $2e(1+\Lambda)/(1-\nu)$ proposals in expectation. At the fine precision used in Section~\ref{sec:floor}, the conservative proof budget is about $1.95\times10^{13}$ synthetic records per query; Appendix~\ref{sec:emp-e2e} distinguishes this budget from the smaller Gibbs-averaged simulation.

Accuracy and optimization precision can therefore be improved together. The rational choice $\zeta=m^{-4}$ preserves the sharp gap along a rational decreasing-risk schedule under Theorem~\ref{mthm:sharp-generalization}, and at fixed risk $\varepsilon\le1/4$ the choice $\zeta=m^{-5}$ suffices (Proposition~\ref{prop:stability}). Every tolerance is then inverse-polynomial, so the learner attains the sharp gap in expected polynomial time.

\subsection{Quantum attainment}

Consider again the encoded inputs $x=g^z\bmod p$ of Section~\ref{sec:setup-body}. Representation and access costs are central to quantum learning comparisons \citep{Aar15,Cil18,Tan19}, including feature-space approaches \citep{SK19,Hav19,ROJDK24}. Here the role of the quantum computer is to recover the exponent. We combine Shor's algorithm \citep{Sho97} with exact modular verification, so that decoding returns either the correct coordinate or an explicit failure. On a training failure the learner returns the uniform law, which has zero cost, and a separate risk budget is allocated to test failures. Coupling these events to the exponent-coordinate learner retains the original data distribution.

\begin{mainthm}[Quantum attainment]\label{mthm:quantum}
Let $p\ge5$ be prime with primitive root $g$ and $2L=p-1$, and let $\varepsilon\in[8/m,1/4]$ and $\zeta>0$ be rational. There is a quantum learner that uses $m$ classical encoded examples, runs in expected time polynomial in $\log p$, $m$, $1/\varepsilon$, $1/\zeta$ and the input bit lengths, and returns a law $Q_D$ over thresholds with the following properties at every target.
\begin{enumerate}
\item[(i)] Its expected operational test error, including decoding failures, is at most $\varepsilon$.
\item[(ii)] Its expected information cost satisfies $|\E\KL(Q_D\Vert P)-\mathcal C_m(\varepsilon)|\le\zeta$.
\item[(iii)] Its expected gap in exponent coordinates satisfies $|\overline G_s(Q)-\overline G_s(Q^*)|\le\sqrt{2\zeta}+\zeta$.
\end{enumerate}
These guarantees hold when the gate errors of each decoding run sum to at most $2^{-11}$ (Lemma~\ref{lem:inexact-gates}), and they use no hardness assumption.
\end{mainthm}

Theorem~\ref{mthm:quantum} combines Theorem~\ref{thm:quantum-attainment} and Corollary~\ref{cor:quantum-gap}. Its gate-error budget is a sum of coherent operator-norm errors per run, not a per-gate depolarizing rate; the local-noise simulations in Section~\ref{sec:floor} test a different model. For primes of bit length $b$ with $m=b^2$ examples, $\varepsilon=1/b$ and $\zeta=b^{-8}$, the excess cost of the learner over the known-target optimum is asymptotic to $1/(4b^2)$ and its expected gap is asymptotic to $1/(2b^3)$, at every target. The learner thus inherits the asymptotic penalty of Theorem~\ref{mthm:law} and the asymptotic gap of Theorem~\ref{mthm:sharp-generalization} while its error vanishes.

For the classical comparison, we invoke the instance- and target-averaged learning reduction under discrete-logarithm hardness \citep{BM84,LAT21}, which establishes hardness of learning and not only of evaluation \citep{HB21}. Both learners receive classical encoded examples. This access model is distinct from coherent quantum examples \citep{BJ95,AW18} and from an unknown quantum process \citep{HKP21}. On encoded inputs it is quantum decoding that makes the statistical optimum accessible. The learner attains the benchmark $\mathcal C_m$ to any inverse-polynomial tolerance, and with it the penalty and gap asymptotics of Theorems~\ref{mthm:law} and \ref{mthm:sharp-generalization} for error budgets up to $1/4$, in expected polynomial time, whereas efficient classical learners do no better than chance in the instance- and target-averaged sense of Proposition~\ref{prop:classical} under the discrete-logarithm assumption.

\section{Numerical results}\label{sec:floor}

\begin{figure}[htbp]
\centering
\includegraphics[width=0.94\linewidth]{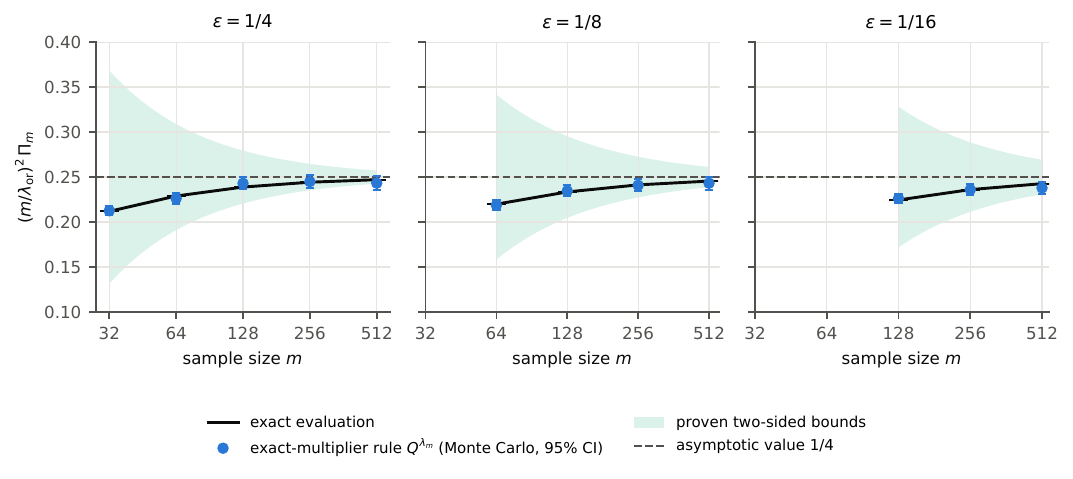}
\caption{Normalized information penalty at $L=10^5$. Exact costs and sampled Gibbs laws using exact multipliers approach the predicted coefficient $1/4$ after normalization by $\lambda_{\rm or}^2/m^2$. The shaded region is the explicit error band of Theorem~\ref{thm:sharp-explicit}; every displayed setting meets its hypotheses. Error bars are 95\% normal Monte Carlo intervals. The calculation is in exponent coordinates with exact multipliers.}
\label{fig:ceiling}
\end{figure}

We evaluate the theory at three levels, beginning with the finite statistical benchmark. Independent enumeration and Blahut--Arimoto optimization reproduce its information curves. The normalized penalty approaches the predicted coefficient within the explicit bounds (Figure~\ref{fig:ceiling}), and continuous-circle calculations confirm the decreasing-risk behavior and the expected gap (Figure~\ref{fig:learning}). A separate simulation of the label-noise model finds the excess cost within about three percent of the prediction $\lambda_{\rm or}^2\E v_D/2$ of Theorem~\ref{thm:noise} at $m=1024$ for flip rates up to $0.3$ (Appendix~\ref{sec:noise-numerics}).

At the second level, we compare the optimum, the noisy midpoint, the median and the uniform law on 600,000 fresh training records in exponent coordinates. At matched expected risk, the optimum saves $0.000871\%$--$0.0180\%$ of the information cost of the midpoint across three configurations, and all twelve pointwise fresh-test intervals contain their model expectations (Appendix~\ref{sec:emp-learning}). The exact optimum thus certifies the calibrated midpoint to within $0.02\%$ of the optimal cost in these configurations.

At the third level, we assemble the learner with decoding. A direct circuit study composes calibration, sampling and gate-level decoding in 49,252 trials across eighteen configurations at tolerance $\zeta=1/4$, six without and twelve with simulated gate noise. The upper endpoints of 95\% Gaussian-reference bands, conditional on the cached calibrations, lie below budget for the information cost in all eighteen configurations and for the conditional risk in sixteen, and the realized test-error intervals contain their model values in seventeen (Appendix~\ref{sec:emp-e2e}). The six $p=131$ cells have only 28 trials in total, including two cells with one trial each; their Gaussian-reference bands are descriptive diagnostics rather than coverage guarantees. The implemented decoder reproduces its proved outcome law to $2.8\times10^{-14}$ in total variation on the 34 enumerated laws through $p=47$. At the four primes tested, $p=11,23,47,59$, the fitted success of the verified two-run block stays above $1/61$, the value used by the block counts, for two-qubit depolarizing rates up to $2.4\times10^{-4}$, $1.0\times10^{-4}$, $4.3\times10^{-5}$ and $3.9\times10^{-5}$, respectively (Appendix~\ref{app:emp}).

Finally, still at the third level, we resolve the information penalty in a simulation with Gibbs-averaged calibration, rather than the sampled-action estimator used in the theorem. At $(p,L,m,\varepsilon)=(131,65,32,1/4)$, the exact penalty is $\Pi_m=0.002624$ nats. An experiment at tolerance $\zeta=1/4096$, with precomputed decoder laws, ten calibrations and 80,000 trials, gives a sample mean cost $\widehat K$ with $(\widehat K-\kappa_M)/\Pi_m=1.004$ and 95\% interval $[0.995,1.012]$ conditional on the realized calibrations. The interval contains the optimum at one, excludes zero additional cost, and excludes the normalized cost $1.028$ of the calibrated midpoint, so the experiment separates the optimizer from the simpler rule (Appendix~\ref{sec:emp-e2e}). This interval does not measure variability over new calibration runs. Since $L=65<4m$, the experiment checks the finite optimum of Proposition~\ref{prop:exact-optimum}, not the bound of Theorem~\ref{thm:sharp-explicit} or the growing-grid limit.

\section{Discussion}\label{sec:related}

The information cost compares statistical experiments at fixed risk \citep{Bla53}. The uniform-reference cost charges for target information as well as for sample dependence, which distinguishes it from the information revealed about the target \citep{Lin56}, the information retained in a representation \citep{TPB99}, predictive redundancy \citep{CB90,HO97}, and the within-target charge in low-information threshold learning \citep{BMNSY18,NY19}. We separate the two contributions through an oracle-relative localization \citep{Cat07}. \citet{BMNSY18} show that every consistent proper learner of thresholds on a domain of size $n$ reveals at least of order $\log\log n/m^2$ bits about its sample under a realizable distribution chosen against the learner. Under uniform inputs, a consistent learner that draws uniformly from the consistent arc reveals an amount that does not vanish; on fine grids it tends to about $0.86$ nats as $m\to\infty$ (Remark~\ref{rem:consistent-information}). By \eqref{eq:localized-decomposition}, the within-target information of the optimizer is at most $\Pi_m\sim\lambda_{\rm or}^2/(4m^2)$ nats, which vanishes, because the optimizer accepts a fixed error budget instead of fitting every label. Within the established connection between stability and learnability \citep{SSSS10}, the contribution here is the explicit rate and the uniform remainder for this constrained learner with a nonsmooth loss.

The posterior-variance principle extends the penalty to other rotation-symmetric observation models with the same circular loss through three checkable conditions. The exact optimum plays the role of a converse: it bounds from below the worst-target information cost of every proper learner at the given risk, and it certifies that the calibrated midpoint rule is within $0.02\%$ of optimal in our finite comparisons, where the cost of that rule would otherwise be an upper bound of unknown tightness. The leading excess cost also equals half the conditional-variance term of noisy rate-dispersion (Corollary~\ref{cor:dispersion}), which connects the penalty to finite-blocklength coding \citep{KV12,KV16}.

For quantum machine learning, we establish a computational route to this information benchmark, with the same guarantees for cost and expected gap up to the stated tolerances. For the task considered, the benchmark gives reference values for proper learners, exact in information cost and to leading order in the training--test gap, which complement the capacity, encoding and noise analyses of variational models \citep{SSM21,Car22,PS23,Wang21,ZZLD26,KR23,KR25,KR25b}. Unlike the representation-information quantities of \citet{BPP21} and the margin bounds of \citet{HP25}, the object here is the minimum KL cost of a prediction law at a fixed population risk. Our simulations resolve the benchmark at the scale of the penalty itself. Since the benchmark is a property of the statistical problem, it applies unchanged to other calibration methods and to error-corrected implementations of the decoder \citep{Pre18,CTV17}.

\paragraph{Scope and next steps.} The exact optimum uses proper thresholds, uniform inputs and rotation symmetry. The gap results concern an expected signed difference, not an absolute or record-wise guarantee; Proposition~\ref{prop:confidence} gives the separate confidence result. The inverse-square penalty requires a growing domain and changes to exponential decay at fixed $L$ (Remark~\ref{sec:failure}). Extending the exact tradeoff beyond these symmetries and reducing calibration costs are natural next questions.

\section{Conclusion}\label{sec:conclusion}

We determined the exact information--risk tradeoff for proper cyclic-threshold learning under uniform inputs and constructed a quantum learner that approaches it on encoded examples. A smaller required error increases the total information cost. More training data, however, reduce the additional cost relative to knowing the target. Under the stated decreasing-risk and growing-grid conditions, the training and test risks agree to first order while both vanish. The joint control of prediction error and gap is what gives this result its learning interpretation.

The sharp inverse-square penalty law identifies posterior uncertainty as the source of the additional cost, and the label-noise result extends that law beyond noiseless version arcs at fixed risk and flip probability. Verified quantum decoding carries the benchmark to encoded inputs with explicit risk, cost and precision budgets. By also certifying the near-optimality of a calibrated midpoint, the exact solution provides a reference for simpler learners rather than relying on a large performance gain over them.





\FloatBarrier
\appendix
\input{00_overview}
\input{B_exact}
\input{C_sharp}
\input{H_generalization}
\input{D_general}
\input{I_label_noise}
\input{E_attainment}
\input{F_gatelevel}

\FloatBarrier
\phantomsection
\addcontentsline{toc}{section}{References}
\bibliographystyle{sn-basic}
\bibliography{references}
\end{document}

%% file: 00_overview.tex
\theoremstyle{defc}
\newtheorem{procedure}[theorem]{Procedure}
\theoremstyle{remc}
\newtheorem{observation}[theorem]{Observation}
\theoremstyle{plainc}
\providecommand{\reg}[1]{\textsf{#1}}

%% file: B_exact.tex
\FloatBarrier
\section{The exact information benchmark}\label{app:proofs-exact}\label{sec:setup}

We derive the known-target benchmark and then apply the same variational identity to the learner's posterior loss. Symmetry converts the posterior calculation into a guarantee for every target, and that guarantee is evaluated exactly from the extreme observations. This supplies both the finite information curve and the reference law used in the generalization comparison.

\subsection{The known-target optimum}\label{sec:cyclic-class}\label{sec:frontiers}

When the target is known, the only freedom is how broadly the prediction is randomized. The losses take the values zero and one once each and $j/L$, $1\le j<L$, twice each, so the sum of the exponential weights is a geometric series, and
\begin{equation}\label{eq:Z-M}
 Z_M(\lambda)=\frac1M\sum_a e^{-\lambda r_s(a)}
 =\frac{1-e^{-\lambda}}M\coth\frac\lambda M,
 \qquad \Phi_M(\lambda)=-\log Z_M(\lambda),\quad Z_M(0)=1.
\end{equation}
For a general loss $g$, write $Z_g=M^{-1}\sum_a e^{-\lambda g(a)}$ and let $Q_g$ denote the law proportional to $e^{-\lambda g}$. The Gibbs variational identity \citep{Csi74,DV75} states that
\begin{equation}\label{eq:Gibbs-identity}
 \KL(q\Vert P)+\lambda\E_qg=\KL(q\Vert Q_g)-\log Z_g.
\end{equation}
The right side is minimized at $q=Q_g$, and every other law pays a KL penalty. For $g=r_s$ the minimizer is the finite-alphabet rate-distortion optimum \citep{Sha59,CT06}. The desired risk is enforced through the mean loss of this optimum,
\begin{equation}\label{eq:rho-M}
 \rho_M(\lambda)=\Phi_M'(\lambda)
 =\frac1{L\sinh(\lambda/L)}-\frac1{e^\lambda-1}
\end{equation}
which decreases strictly from $1/2$ to zero because $\Phi_M''=-\Var_{Q_{r_s}}(r_s)<0$. Hence a unique $\lambda_{\rm or}$ gives the prescribed risk $\varepsilon\in(0,1/2)$. At that multiplier the least cost is
\begin{equation}\label{eq:kappa-M}
 \kappa_M(\varepsilon)=\sup_{\lambda\ge0}\{\Phi_M(\lambda)-\lambda\varepsilon\}
 =\Phi_M(\lambda_{\rm or})-\lambda_{\rm or}\varepsilon,
 \qquad \kappa_M'(\varepsilon)=-\lambda_{\rm or}.
\end{equation}
The slope follows by differentiating at the unique optimizer \citep{Csi75}. At the endpoints, the costs are $\log M$ at zero risk and zero at risk at least $1/2$; negative risks are infeasible.

To compare the finite grid with the continuous circle, whose normalizer is $Z_\infty=(1-e^{-\lambda})/\lambda$, let $\lambda_\infty$ and $\kappa_\infty$ be the risk-$\varepsilon$ multiplier and least cost of the circle. Then
\begin{equation}\label{eq:finite-grid}
 \frac{Z_M}{Z_\infty}=x\coth x,\quad
 1\le x\coth x\le1+x^2/3\quad(x=\lambda/M),\qquad
 0\le\kappa_\infty-\kappa_M\le\frac{\lambda_\infty^2}{3M^2}.
\end{equation}
The elementary hyperbolic bounds follow by differentiation and coefficient comparison, and evaluating the finite dual at $\lambda_\infty$ bounds the cost difference. Thus the fixed-risk grid error is smaller than the $m^{-2}$ sampling effect when $L/m\to\infty$. Combined with $\lambda_\infty\varepsilon\to1$, the same bound recovers $\kappa_M=\log(1/\varepsilon)-1+o(1)$ when $\varepsilon\to0$ and $L\varepsilon\to\infty$.

\subsection{Symmetry and the worst-target guarantee}\label{sec:remote}

The same calculation extends to the observation models used in Appendix~\ref{app:general}. Consider a countable record space with laws $\Prob_s$ and a rotation action satisfying $\Prob_{s+t}(\tau_td)=\Prob_s(d)$, retaining the hypothesis family, circular loss and uniform reference. We write $\mathcal X$ for such an experiment and mark its quantities by this subscript; the cyclic-threshold experiment with $m$ examples carries the subscript $m$. Under $S\sim P$, let $\pi_d(s)=\Prob(S=s\mid D=d)$ and
\begin{equation}\label{eq:minimax-tilt}
 g_d(a)=\E[r_S(a)\mid d],\qquad
 Z_d(\lambda)=\frac1M\sum_a e^{-\lambda g_d(a)}.
\end{equation}
The corresponding Gibbs law $Q_{g_d}$ is denoted by $Q_d^\lambda$. This conditional-mean-loss reduction is standard in indirect rate-distortion theory \citep{DT62,Wit80,KV16}. For circular distance, we retain the full posterior mean loss; a squared-error decomposition does not apply \citep{WZ70}.

To connect this posterior solution to a guarantee for every target, we first average over internal law-selection coins, which cannot increase KL. For the resulting channel $W_d(a)$, the chain rule gives
\[
 \E\KL(W_D\Vert P)=I(D;A)+\KL(\E W_D\Vert P).
\]
Next, we average $W_{\tau_td}(a+t)$ over rotations. Each rotated channel has the same Bayes risk and mutual information as $W$, because the record marginal under the uniform prior is invariant under $\tau_t$, and its risk and cost at target $s$ are those of $W$ at $s+t$. By convexity, the average cannot increase mutual information, worst-target risk or worst-target cost. The resulting channel has a uniform marginal and identical performance at every target, so its cost equals its mutual information.

Conversely, mutual information is bounded by the worst-target cost of any feasible learner. Both optima therefore coincide with the indirect rate-distortion value $R_{S,D}(\varepsilon)$, and $\kappa_M=R_S$ is recovered when $D=S$. This Bayes--minimax equality uses the stated symmetry; it is not a general property of minimax excess risk \citep{HKS23}.

Applying \eqref{eq:Gibbs-identity} to each posterior loss gives the least worst-target value of $K_s+\lambda R_s$:
\begin{equation}\label{eq:VX-derivative}
 \begin{aligned}
 \mathcal V_{\mathcal X}(\lambda)&=-\E\log Z_D(\lambda)
     =\Phi_M(\lambda)+\Delta_{\mathcal X}(\lambda),\\
 \Delta_{\mathcal X}(\lambda)&=\E\log\frac{Z_M(\lambda)}{Z_D(\lambda)}.
 \end{aligned}
\end{equation}
By Jensen's inequality, $Z_d\le Z_M$ and hence $\Delta_{\mathcal X}\ge0$. Equivalently, \eqref{eq:Gibbs-identity} gives $\log(Z_M/Z_d)=\min_q\sum_s\pi_d(s)\KL(q\Vert Q_{r_s})$, the ambiguity of a logarithmic opinion pool of the known-target laws \citep{Hes98}. Differentiation identifies the risk and its rate of change:
\[
 \mathcal V_{\mathcal X}'(\lambda)=\E\E_{Q_D^\lambda}g_D,
 \qquad
 \mathcal V_{\mathcal X}''(\lambda)=-\E\Var_{Q_D^\lambda}(g_D).
\]
As the multiplier increases, the risk moves from $1/2$ toward the floor $\underline\varepsilon_{\mathcal X}=\E\min_a g_D(a)$. At an interior feasible risk, choose $\lambda_{\mathcal X}$ with $\mathcal V_{\mathcal X}'=\varepsilon$; the Gibbs rule then attains $\mathcal C_{\mathcal X}(\varepsilon)=\sup_{\lambda\ge0}\{\mathcal V_{\mathcal X}(\lambda)-\lambda\varepsilon\}$ at every target.

Since the two cost curves generally use different multipliers, we also track the oracle's dual loss away from its optimum: $\Gamma_\varepsilon(\lambda)=\kappa_M-\Phi_M(\lambda)+\lambda\varepsilon\ge0$. Evaluating each dual at the other's optimizer gives, for the penalty $\Pi_{\mathcal X}=\mathcal C_{\mathcal X}-\kappa_M$,
\begin{equation}\label{eq:gp-sandwich}
 \Delta_{\mathcal X}(\lambda_{\rm or})\le\Pi_{\mathcal X}(\varepsilon)
 =\Delta_{\mathcal X}(\lambda_{\mathcal X})-\Gamma_\varepsilon(\lambda_{\mathcal X})
 \le\Delta_{\mathcal X}(\lambda_{\mathcal X}).
\end{equation}
This comparison is used throughout the cost proofs. Its lower bound holds at every $0<\varepsilon<1/2$; the equality and upper bound require interior feasibility.

\subsection{The finite-sample information curve}\label{sec:exact}

For cyclic thresholds at target zero, the residues $U_i=X_i\bmod L$ are independent uniforms on $\{0,\ldots,L-1\}$. Intersecting their label constraints gives
\begin{equation}\label{eq:version-geometry}
 V(D)=[-N_-,N_+]\pmod M,\qquad
 N_-=L-1-\max_iU_i,\quad N_+=\min_iU_i,\quad N=N_-+N_++1.
\end{equation}
The posterior is uniform on this arc, the prior restricted to the version space \citep{HGC01}, because every consistent target has the same likelihood. For range $L-n>0$ there are $n$ possible minima, and inclusion--exclusion counts the records that attain both extremes; for range zero, all residues coincide. Consequently, the width has the law $p_n=\Prob(N=n)$ given by
\begin{equation}\label{eq:version-law}
 p_n=\frac n{L^m}\bigl[(L-n+1)^m-2(L-n)^m+(L-n-1)^m\bigr]\quad(1\le n<L),
 \qquad p_L=L^{1-m}.
\end{equation}
To pass from finite sums to growing-domain estimates, we couple $U_i=\lfloor LT_i\rfloor$ to independent uniform $T_i\in[0,1)$. The continuous width $\Omega=1-\max T_i+\min T_i$ satisfies $|N-L\Omega|<1$ and $N-1<L\Omega$. It has the $\operatorname{Beta}(2,m-1)$ law for $m\ge2$, with $\Omega=1$ for $m=1$ \citep{DN03}.

The exact sums use the joint tail $\Prob(N_-\ge a,N_+\ge b)=[1-(a+b)/L]_+^m$. Combining the two descriptions gives
\begin{equation}\label{eq:version-moments}
 \begin{aligned}
 \E\Omega^k&=\frac{(k+1)!}{(m+1)\cdots(m+k)},\\
 \E N&=1+2\sum_{t=1}^{L-1}(1-t/L)^m,\qquad
 \E(N^2-1)=6\sum_{t=1}^{L-1}t(1-t/L)^m.
 \end{aligned}
\end{equation}
In particular $\E(N-1)^2\le6L^2/[(m+1)(m+2)]$.

Translating the arc to $\{0,\ldots,n-1\}$, with center $c=(n-1)/2$, and summing distances gives
\begin{equation}\label{eq:posterior-risk}
 g_n(a)=\begin{cases}
 [(a-c)^2+(n^2-1)/4]/(Ln),&0\le a\le n-1,\\
 (a-c)/L,&n-1\le a\le L.
 \end{cases}
\end{equation}
The remaining values are determined by the reflection $g_n(n-1-a)=g_n(a)$ and the antipodal identity $g_n(a+L)=1-g_n(a)$. The minimum $h_n=\lfloor n^2/4\rfloor/(Ln)$ occurs at one median for odd $n$ and two for even $n$, and the coupling gives $|\E h_N-1/[2(m+1)]|\le1/(2L)$. Selecting uniformly from the medians is equivariant and fits every label, so it attains this Bayes risk and the same expected gap at every target. No proper rule improves on it, which establishes the stated error floor.

The same geometry determines the conditional partition, which depends only on $n$. Separating its linear portions gives
\begin{equation}\label{eq:linear-arc-mass}
 \begin{aligned}
 T_n&=\frac{e^{-\varrho(n-1)/2}}L\frac{1-e^{-\varrho(L-n+2)}}{1-e^{-\varrho}},
       \qquad \varrho=\lambda/L,\quad t_n=T_n/Z_M,\\
 \mathcal Z_n&=T_n+\frac1{2L}\sum_{a=1}^{n-2}
       \bigl(e^{-\lambda g_n(a)}+e^{-\lambda(1-g_n(a))}\bigr)\quad(2\le n\le L),
       \qquad\mathcal Z_1=Z_M.
 \end{aligned}
\end{equation}
The values at $\lambda=0$ are taken by continuity. Then $\mathcal V_m=-\sum_np_n\log\mathcal Z_n$, and the exact cost curve follows by duality. Since every $g_n$ is nonconstant, the interior multiplier is unique and $\mathcal C_m'=-\lambda_m$.

At the floor only medians may be selected, because every conditional excess loss must vanish. Uniform selection gives $\mathcal C_m(\underline\varepsilon)=\log M-\Prob(N\text{ even})\log2$, which is also the limiting dual value as $\lambda\to\infty$. The cost is infinite below the floor and zero for $\varepsilon\ge1/2$. With no observations, $g_D\equiv1/2$, so the floor is $1/2$.

\begin{proposition}[Exact finite-sample optimum]\label{prop:exact-optimum}
Let $m\ge1$ and $L\ge2$, with $p_n$, $g_n$, $h_n$ and $\mathcal Z_n$ as in \eqref{eq:version-law}, \eqref{eq:posterior-risk} and \eqref{eq:linear-arc-mass}, and let $\mathcal V_m(\lambda)=-\sum_np_n\log\mathcal Z_n(\lambda)$.
\begin{enumerate}
\item[(i)] The error floor is $\underline\varepsilon_{m,L}=\sum_np_nh_n$. It is attained at every target by selecting uniformly among the medians of $V(D)$, and $|\underline\varepsilon_{m,L}-1/[2(m+1)]|\le1/(2L)$.
\item[(ii)] For $\underline\varepsilon_{m,L}<\varepsilon<1/2$ there is a unique $\lambda_m>0$ with $\mathcal V_m'(\lambda_m)=\varepsilon$, and
\[
 \mathcal C_m(\varepsilon)=\sup_{\lambda\ge0}\{\mathcal V_m(\lambda)-\lambda\varepsilon\}
 =\mathcal V_m(\lambda_m)-\lambda_m\varepsilon,\qquad \mathcal C_m'(\varepsilon)=-\lambda_m .
\]
The Gibbs rule \eqref{eq:body-exact-rule} with this multiplier has $R_s=\varepsilon$ and $K_s=\mathcal C_m(\varepsilon)$ at every target.
\item[(iii)] $\mathcal C_m(\underline\varepsilon_{m,L})=\log M-\Prob(N\text{ even})\log2$. The cost is infinite below the floor and zero for $\varepsilon\ge1/2$.
\end{enumerate}
\end{proposition}
\begin{proof}
Part (i) is shown after \eqref{eq:posterior-risk}. For (ii), Appendix~\ref{sec:remote} applies with $Z_D=\mathcal Z_N$, so that $\mathcal V_{\mathcal X}=\mathcal V_m$. The multiplier is unique because every $g_n$ is nonconstant, which makes $\mathcal V_m$ strictly concave. Part (iii) is the preceding paragraph.
\end{proof}

The exact curve can now be compared with a simple relaxation of the earlier bound on the same scale. Two independent posterior draws have mean separation $\delta_m=\E[(N^2-1)/(3LN)]=2/[3(m+1)]+O(1/L)$, so $\delta_m\sim2/(3m)$ when $m\to\infty$ and $L/m\to\infty$. Dropping the nonnegative conditional-information subtraction in Theorem~H.1 of \citet{HMKS21} gives $\mathcal C_m(\varepsilon)\le\kappa_M(\varepsilon-\delta_m)$ when $\delta_m<\varepsilon$, and hence an $O(m^{-1})$ upper bound at fixed interior risk. This rate describes the relaxed bound, not a claimed limit of Theorem~H.1 with its conditional-information term retained. The exact optimization above and the risk-matched expansion in Appendix~\ref{app:sharp} establish the $m^{-2}$ correction and its remainder directly.

\subsection{Oracle-relative information and generalization}\label{sec:generalization-proof}

The known-target optimum also provides a reference for generalization. At a fixed target, write $G_{s,D}(q)=r_s(q)-\widehat r_D(q)$ and draw $A\sim Q_{D,U}$, including law-selection coins $U$. For any full-support reference $P_0$ independent of the record, the bounded-loss information bound \citep{XR17,RZ16} and the KL chain rule give
\begin{equation}\label{eq:body-expected-gen}
 |\overline G_s(Q)|\le\sqrt{\frac{I(A;D\mid S=s)}{2m}}
 \le\sqrt{\frac{\E_{D,U\mid s}\KL(Q_{D,U}\Vert P_0)}{2m}}.
\end{equation}
The first inequality is the standard one, applied separately to both signs of the gap. In the chain rule, $U$ is included before marginalizing, so independent calibration failures remain in the charge. Throughout this argument we keep the target fixed, which preserves the i.i.d.\ sampling assumption.

The uniform reference includes the cost of target information. To remove that baseline, we use the known-target Gibbs law $P_s^{\rm or}=Q_{r_s}$ at $\lambda=\lambda_{\rm or}$. By \eqref{eq:Gibbs-identity},
\begin{equation}\label{eq:localized-identity}
 \E_{D,U\mid s}\KL(Q_{D,U}\Vert P_s^{\rm or})
 =K_s(Q)-\kappa_M+\lambda_{\rm or}(R_s(Q)-\varepsilon).
\end{equation}
This identity retains both the risk slack and internal randomness. For the optimal equalizer, both constraints are attained, which gives the localized decomposition \citep{Cat07}
\begin{equation}\label{eq:localized-decomposition}
 \Pi_m=I(D;A^*\mid S=s)+\KL(\E_{D\mid s}Q_D^*\Vert P_s^{\rm or}).
\end{equation}
The decomposition separates dependence on the particular record from displacement of the mean prediction law relative to the oracle.

\begin{remark}[Information of a consistent learner]\label{rem:consistent-information}
The record-dependence term does not vanish for a learner that fits every label. Let the learner draw $A$ uniformly from $V(D)$, so that $I(D;A\mid S=s)$ is the entropy of the marginal law of $A$ minus $\E\log N$. In the coordinate $t=ma/L$, as $m\to\infty$ and $L/m\to\infty$, the arc converges in law to $(-\tau_-,\tau_+)$ with independent unit exponential variables $\tau_\pm$, and $A$ has the limiting marginal density $f(t)=\E[\mathbf1\{-\tau_-<t<\tau_+\}/(\tau_++\tau_-)]=e^{-|t|}-|t|E_1(|t|)$, with $E_1$ the exponential integral. The limiting information is therefore
\[
 h(f)-\E\log(\tau_++\tau_-)\approx1.2796-0.4228=0.857\ \text{nats},
\]
where $h$ is the differential entropy, evaluated by quadrature, and $\E\log(\tau_++\tau_-)=1-\gamma_{\rm E}$ with Euler's constant $\gamma_{\rm E}$. A simulation at $m=64$ and $L=4096$ gives $0.85$ nats. By \eqref{eq:localized-decomposition}, the same term is at most $\Pi_m$ for the optimizer.
\end{remark}

\begin{corollary}[Expected gap under a cost tolerance]\label{cor:localized-generalization}
At $\underline\varepsilon_{m,L}<\varepsilon<1/2$, let a proper learner satisfy $R_s(Q)\le\varepsilon$ and $K_s(Q)\le\mathcal C_m(\varepsilon)+\zeta$ at every target, with $\zeta\ge0$. Then $|\overline G_s(Q)|\le\sqrt{(\Pi_m(\varepsilon)+\zeta)/(2m)}$ at every target.
\end{corollary}
\begin{proof}
By \eqref{eq:localized-identity}, the expected KL to $P_s^{\rm or}$ is at most $\Pi_m+\zeta$. Since this reference is independent of the record at fixed $s$, \eqref{eq:body-expected-gen} applies.
\end{proof}

At fixed risk, as $m\to\infty$ and $L/m\to\infty$, the zero-tolerance bound is asymptotically $\lambda_{\rm or}/(2\sqrt2\,m^{3/2})$. A tolerance $\zeta=O(m^{-2})$ preserves this order, while fixed $\zeta$ gives only $O(m^{-1/2})$. Appendix~\ref{app:sharp-generalization} obtains the smaller actual gap by averaging the training losses themselves.

%% file: C_sharp.tex
\FloatBarrier
\section{The quadratic information penalty}\label{app:sharp}\label{sec:penalty}

We prove the information law by isolating the cancellation described in the main text. The proof compares the two costs for a single consistent interval, then averages over interval widths, and finally matches the prediction risks. Retaining the approximation errors at each step also gives the finite-sample band in Figure~\ref{fig:ceiling}.

\subsection{Conditional cancellation and the loss corners}\label{sec:sharp-per-record}

For an arc of size $n$, we write $\delta_n(\lambda)=\log[Z_M(\lambda)/\mathcal Z_n(\lambda)]$ and $\Delta_m(\lambda)=\E\delta_N(\lambda)$. On each linear portion of the circular loss, center the uniform target $S\in\{0,\ldots,n-1\}$ at $c=(n-1)/2$; the loss fluctuation is then $\pm(S-c)/L$, with exponential moment and quadratic term
\[
 G_n(\varrho)=\frac{\sinh(n\varrho/2)}{n\sinh(\varrho/2)},\qquad
 \alpha_n=\frac{\varrho^2(n^2-1)}{24},\qquad \varrho=\lambda/L.
\]
Thus $\alpha_n$ is half the squared multiplier times the normalized posterior variance. The comparison extends across the loss corners by the following convex-order bound.

\begin{lemma}[The effect of a corner]\label{lem:folded-majorization}
Let $n\ge3$, $S\sim\Unif\{0,\ldots,n-1\}$, and $a\in\{1,\ldots,n-2\}$. For every convex $\varphi$,
\[
 \E\varphi\bigl(|a-S|-\E|a-S|\bigr)
 \le\E\varphi\bigl(S-(n-1)/2\bigr).
\]
\end{lemma}
\begin{proof}
By reflection, we take $a\le n-1-a$ and order the distances as $x_i=\lfloor i/2\rfloor$ for $i\le2a+1$ and $x_i=i-1-a$ thereafter, and the locations as $y_i=i-1$. Their centered difference is nonincreasing and sums to zero: apart from a constant, it is $1-\lceil i/2\rceil$ followed by $-a$. Its initial partial sums are therefore nonnegative, so the centered locations majorize the centered distances, and the convex-sum inequality follows \citep{MOA11}.
\end{proof}

With $t_n=T_n/Z_M$ from \eqref{eq:linear-arc-mass}, applying the lemma to the exponentials at an action and its antipode gives
\begin{equation}\label{eq:majorization-sandwich}
 t_n\log G_n\le\delta_n\le\log G_n\le\alpha_n
 \qquad(2\le n\le L,\ \lambda>0).
\end{equation}
For the upper bound, set $\mathcal R_a=\E e^{-\lambda(r_S(a)-g_n(a))}$, so that $Z_M=(2L)^{-1}\sum_a e^{-\lambda g_n(a)}\mathcal R_a$ by translation. Jensen's inequality and the lemma place $\mathcal R_a$ between one and $G_n$, with equality in the upper bound on the linear portions. Hence $Z_M\le G_n\mathcal Z_n$, and then $\log G_n\le\alpha_n$ by integrating $(\log(\sinh z/z))'\le z/3$ from $\varrho/2$ to $n\varrho/2$ using \eqref{eq:finite-grid}.

For the lower bound, retaining the linear portions gives $Z_M-\mathcal Z_n\ge(G_n-1)T_n$, and the concavity of $\log(1+x(G_n-1))$, applied at $x=T_n/\mathcal Z_n\ge t_n$, gives the left side of \eqref{eq:majorization-sandwich}. Also, $0<t_n\le1$ and $\delta_2=\log G_2$.

At $n=1$ or $\lambda=0$, the gap vanishes. Otherwise $\delta_n\le\lambda^2(n-1)^2/(8L^2)$; averaging the sharper variance bound gives
\begin{equation}\label{eq:conditional-excess-upper}
 \Delta_m\le\frac{\lambda^2\E(N^2-1)}{24L^2}
 \le\frac{3\lambda^2}{4(m+1)(m+2)}.
\end{equation}
The last inequality uses $(n^2-1)/24\le(n-1)^2/8$ and the moments in Appendix~\ref{sec:exact}. This bound will also control the calibration range.

\subsection{Moment control of the remainder}\label{sec:sharp-ingredients}\label{sec:sharp-moments}

After averaging over the width, the second moment determines the coefficient and two higher moments control the corner and Taylor errors. All three are bounded in terms of the continuous width $\Omega$ of \eqref{eq:version-moments}.

\begin{lemma}[Moments needed in the expansion]\label{lem:moment-bounds}
For $m\ge2$ and $L\ge2$, the leading moment satisfies
\[
 -1\le\E(N^2-1)-\frac{6L^2}{(m+1)(m+2)}\le\frac14. \tag{i}
\]
Under the coupling in Appendix~\ref{sec:exact}, the higher moments are bounded by averaging
\begin{align*}
 (N^2-1)(N-1)&\le L^3\Omega^3+2L^2\Omega^2,\tag{ii}\\
 (N^2-1)^2&\le L^4\Omega^4+4L^3\Omega^3+4L^2\Omega^2.\tag{iii}
\end{align*}
Each expectation on the right is the beta moment in \eqref{eq:version-moments}.
\end{lemma}
\begin{proof}
For (i), we apply the trapezoidal rule with mesh $h=1/L$ to $f(x)=x(1-x)^m$, whose integral is $1/((m+1)(m+2))$ and whose sum is $\E(N^2-1)/(6L^2)$. The Peano kernel is nonnegative and at most $h^2/8$. Since $f''$ changes sign only once, at $2/(m+1)$, the integrals of its positive and negative parts are at most $1/3$ and $4/3$, respectively. Multiplication by $6L^2$ gives (i).

For (ii)--(iii), we factor $N^2-1=(N-1)(N+1)$ and use $N-1\le L\Omega$ and $N+1\le L\Omega+2$. Averaging then requires only the beta moments already given.
\end{proof}

We normalize the second moment as $\beta=m^2\E(N^2-1)/(24L^2)$ and write $\mu=m/L$ for the relative grid resolution. By part (i), $\beta\to1/4$ when $m\to\infty$ and $L/m\to\infty$.

For a matching lower bound, symmetry gives $G_n\ge1+\alpha_n$ and hence $\log G_n\ge\alpha_n-\alpha_n^2/2$. Bounding \eqref{eq:linear-arc-mass} using $2/(1+e^{-\varrho})\ge1$, $e^{-x}\ge1-x$ and the concavity of $1-e^{-\lambda y}$ gives $t_n\ge1-\varrho(n-1)/2-(n-2)/L$. Combined with $0\le t_n\le1$, this separates the two errors:
\[
 \delta_n\ge\alpha_n
   -\underbrace{(\varrho/2+1/L)\alpha_n(n-1)}_{\text{loss corners}}
   -\underbrace{\alpha_n^2/2}_{\text{Taylor remainder}}.
\]
Averaging with (ii)--(iii) gives
\begin{equation}\label{eq:lagrange-bounds}
 \beta-\ell_{m,L}(\lambda)\le(m/\lambda)^2\Delta_m(\lambda)\le\beta.
\end{equation}
The same two contributions give the remainder
\[
 \ell_{m,L}(\lambda)=\frac{\lambda/2+1}{m}\left(1+\frac\mu2\right)
 +\frac5{48}\left(\frac\lambda m\right)^2\left(1+\frac{4\mu}5+\frac{\mu^2}5\right).
\]
Here each denominator factor $m+j$ is bounded below by $m$. Both contributions vanish when $m\to\infty$, $\lambda/m\to0$ and $L/m\to\infty$. With the limit of the normalized second moment, this proves the coefficient at a common multiplier.

\subsection{The cost of matching risks}\label{sec:sharp-multiplier}

To locate the learner's multiplier, note that concavity and the half-step identity for $Z_M$ give
\begin{equation}\label{eq:minimax-risk-secant}
 \mathcal V_m'(\lambda)\le\frac{2[\mathcal V_m(\lambda)-\mathcal V_m(\lambda/2)]}{\lambda}
 \le\frac{2\log2}{\lambda}+\frac{3\lambda}{2(m+1)(m+2)}.
\end{equation}
The oracle increment is bounded by $\log2$ using $\coth x/\coth(2x)\le2$, and the remainder by \eqref{eq:conditional-excess-upper}. At $\lambda=2/\varepsilon$, the right side is at most $\varepsilon[\log2+3/(m\varepsilon)^2]<\varepsilon$ for $0<\varepsilon<1/2$ and $m\varepsilon\ge4$. The risk is therefore above the floor, and
\begin{equation}\label{eq:minimax-multiplier}
 \lambda_m(\varepsilon)<2/\varepsilon,\qquad
 0\le\Pi_m(\varepsilon)\le\frac3{(m+1)(m+2)\varepsilon^2}.
\end{equation}
The cost bound follows from \eqref{eq:gp-sandwich}. To sharpen this multiplier bracket, we use the quadratic dual loss incurred by moving away from the oracle optimum.

\begin{lemma}[Oracle slope and curvature]\label{lem:oracle-curvature}
Let $0<\varepsilon\le1/4$ and $L\varepsilon\ge1$. Define
\[
 \sigma(x)=\frac{x}{2\sinh(x/2)},\qquad
 \omega_\varepsilon=\frac{1/(2\varepsilon)}{e^{1/(2\varepsilon)}-1},\qquad
 \chi=1-\sech\frac{2}{L\varepsilon}+\sigma\left(\frac1{2\varepsilon}\right)^2.
\]
(i) The slope satisfies $1/(2\varepsilon)\le\lambda_{\rm or}\le1/\varepsilon$ and
$\lambda_{\rm or}\varepsilon\ge1-1/[6(L\varepsilon)^2]-\omega_\varepsilon>1/2$.

(ii) For $\lambda_{\rm or}\le\lambda\le2/\varepsilon$,
\[
 \Gamma_\varepsilon(\lambda)\ge(1-\chi)
 \left[\frac\lambda{\lambda_{\rm or}}-1-\log\frac\lambda{\lambda_{\rm or}}\right].
\]
The upper slope bound $\lambda_{\rm or}<1/\varepsilon$ holds for every $0<\varepsilon<1/2$.
\end{lemma}
\begin{proof}
The upper bound on the slope follows from $\rho_M(\lambda)<1/\lambda$. For the lower bound, we evaluate \eqref{eq:rho-M} at $y_0=1/(2\varepsilon)$. The elementary inequality $x/\sinh x\ge1-x^2/6$ at $x=y_0/L\le1/2$, together with $y_0/(e^{y_0}-1)\le2/(e^2-1)<1/3$, gives $\rho_M(y_0)>\varepsilon$. Since the mean loss is decreasing, $\lambda_{\rm or}$ lies above $y_0$. Applying the same inequality at $\lambda_{\rm or}/L$ and using the decrease of $y/(e^y-1)$ proves (i).

For the curvature, differentiating the mean loss and using $\tanh y\le y$ gives
\begin{equation}\label{eq:oracle-second-derivative}
 \Gamma_\varepsilon''(w)\ge\frac{\sech(w/L)-\sigma(w)^2}{w^2}.
\end{equation}
Since $\sech$ and $\sigma$ decrease on the positive half-line, the numerator is at least $1-\chi$ on the stated interval. Integrating twice from the oracle optimum, where the dual loss and its derivative vanish, gives (ii).
\end{proof}

To compare the constrained optima, we also assume $m\varepsilon\ge4$ and write $\xi=1/(m\varepsilon)$ and $\ell=\ell_{m,L}(1/\varepsilon)$. For $\chi<1$, the relative multiplier shift and its cost are bounded in terms of
\[
 \theta_1=\xi\sqrt{\frac{32\beta}{1-\chi}},\qquad
 q=\frac{2(1+\theta_1)\beta\xi^2}{1-\chi}.
\]
When $q<1$,
\begin{equation}\label{eq:constrained-bounds}
 \beta-\ell\le(m/\lambda_{\rm or})^2\Pi_m\le\frac\beta{1-q}.
\end{equation}
The lower bound needs only $m\ge2$ and $0<\varepsilon<1/2$; below the floor it holds with infinite cost. For risk normalization, when $0<\varepsilon\le1/4$ and $L\varepsilon\ge1$, multiply by $(\lambda_{\rm or}\varepsilon)^2$, which is bounded above by one and below by $[1-(\xi\mu)^2/6-\omega_\varepsilon]^2$, and replace a negative lower bound by zero.

The lower bound follows from \eqref{eq:lagrange-bounds} at $\lambda_{\rm or}$, using $\lambda_{\rm or}<1/\varepsilon$ and the monotonicity of $\ell_{m,L}$ in $\lambda$. For the upper bound, put $\theta=\lambda_m/\lambda_{\rm or}-1$ and $\gamma_0=\beta\lambda_{\rm or}^2/m^2\le\beta\xi^2$. If $\theta\le0$, then $\Pi_m\le\gamma_0$ by \eqref{eq:gp-sandwich}. Otherwise $\theta<3$, and the curvature lemma gives
$\Gamma_\varepsilon(\lambda_m)\ge(1-\chi)\theta^2/[2(1+\theta)]$.
Since $\Gamma_\varepsilon(\lambda_m)\le\Delta_m(\lambda_m)<4\beta\xi^2$, it follows that $\theta<\theta_1$. Set $b_1=(1-\chi)/(2(1+\theta_1))$ and complete the square in $\gamma_0(1+\theta)^2-b_1\theta^2$, whose maximum is $\gamma_0/(1-\gamma_0/b_1)$; using $\gamma_0/b_1\le q<1$ proves \eqref{eq:constrained-bounds}.

\subsection{Finite-sample precision of the coefficient}\label{sec:sharp-bounds}\label{sec:sharp-law}

Substituting explicit sample-size and grid conditions into these bounds gives an error band for the limiting coefficient.

\begin{theorem}[Finite-sample error around the coefficient]\label{thm:sharp-explicit}
If $L\ge4m$ and $8/m\le\varepsilon\le1/4$, define
\begin{align*}
 F_{\rm or}&=\left(1+\frac m{2L}\right)
       \left(\frac1{2m\varepsilon}+\frac1m\right)
       +\frac3{4(m+1)}+\frac{(m/L)^2}{24}
       +\frac{0.13}{(m\varepsilon)^2},\\
 F&=F_{\rm or}+\frac{0.01}{(m\varepsilon)^2}
             +\frac{0.3e^{-1/(2\varepsilon)}}{\varepsilon}.
\end{align*}
Then
\begin{align*}
 \left|(m/\lambda_{\rm or})^2\Pi_m-\frac14\right|&\le F_{\rm or},\\
 -F\le(m\varepsilon)^2\Pi_m-\frac14
 &\le\frac{(m/L)^2}{96}+\frac{0.81}{(m\varepsilon)^2}\le F.
\end{align*}
In particular, $\Pi_m\le0.264/(m\varepsilon)^2$.
\end{theorem}
\begin{proof}
The hypotheses give $m\ge32$, $\xi\le1/8$ and $\mu\le1/4$. The bounds in Table~\ref{tab:constants} follow from Lemmas~\ref{lem:moment-bounds} and \ref{lem:oracle-curvature} and the definitions of $\theta_1$ and $q$.
\begin{table}[H]
\centering\small
\begin{tabular}{@{}lll@{}}
\toprule
Quantity & Bound & Role\\
\midrule
$\beta$ & $<0.2507$ & Normalized second moment\\
$1-\chi$ & $>0.2739$ & Available curvature\\
$\theta_1$ & $\le0.677$ & Relative multiplier shift\\
$q$ & $\le3.07\xi^2\le0.048$ & Cost of changing the multiplier\\
\bottomrule
\end{tabular}
\caption{Constants in the proof of Theorem~\ref{thm:sharp-explicit}, valid for $L\ge4m$ and $8/m\le\varepsilon\le1/4$.}
\label{tab:constants}
\end{table}
The curvature row uses $\sech(1/16)\ge511/512$ and $\sinh(1)>5923/5040$. Substituting the rows into \eqref{eq:constrained-bounds} gives the stated upper error $\mu^2/96+0.81\xi^2$. Since $0.81\xi^2<\xi/2$, this is below both error bounds; at $\mu=1/4$ and $\xi=1/8$, it yields the constant $0.264$.

For the lower side, we combine the nonnegative lower bound in \eqref{eq:constrained-bounds} with $r^2\ge2r-1$ at $r=\lambda_{\rm or}\varepsilon$ and obtain
\[
 \tfrac14-(m\varepsilon)^2\Pi_m\le(\tfrac14-\beta)+\ell
       +2\beta[(\xi\mu)^2/6+\omega_\varepsilon].
\]
The moment error is at most $3/[4(m+1)]+\mu^2/24$ and the remainder at most $(1+\mu/2)(\xi/2+1/m)+0.1264\xi^2$. The slope corrections contribute at most $0.0053\xi^2$ and $0.3e^{-1/(2\varepsilon)}/\varepsilon$, using $2\beta\mu^2/6\le0.0053$ and $\beta/(1-e^{-2})<0.3$. Summing gives $F$; omitting the slope correction gives $F_{\rm or}$.
\end{proof}

The relative error of the fixed-risk law is therefore at most $4F_{\rm or}$ when $\varepsilon\le1/4$. Along sequences with $\varepsilon\to0$, $m\varepsilon\to\infty$ and $L/m\to\infty$, the relative error of $1/[4(m\varepsilon)^2]$ is at most $4F$. Appendix~\ref{app:general} extends the fixed-risk result to all $\varepsilon<1/2$, without the small-risk estimates used for these explicit constants.

\begin{corollary}[Sample size for a prescribed information penalty]\label{cor:samplesize}
Fix $\varepsilon\in(0,1/2)$ and let the target penalty $\varpi\to0$ with $L\sqrt\varpi\to\infty$. The least sample size $m_\varpi$ with $\Pi_m(\varepsilon)\le\varpi$ satisfies $m_\varpi\sim\lambda_{\rm or}(\varepsilon)/(2\sqrt\varpi)$.
\end{corollary}
\begin{proof}
The inversion of the asymptotic law of Theorem~\ref{mthm:law} rests on monotonicity in sample size: a learner may ignore additional examples. The multiplier is bounded above by $1/\varepsilon$ and away from zero because $\rho_M$ increases with $L$. Evaluating the law at integers nearest to $(1\pm\tau)\lambda_{\rm or}/(2\sqrt\varpi)$ gives penalties $(1+o(1))\varpi/(1\pm\tau)^2$. These bracket $m_\varpi$, and the claim follows by letting $\tau\downarrow0$.
\end{proof}

\begin{remark}[Regime of the inverse-square law]\label{sec:failure}
The law has two boundaries. At $m=1$ and even $L$, the floor is $1/4$ and $\mathcal C_1(1/4)=\log L$, while $\kappa_M(1/4)$ has a finite limit. At fixed $L$, ambiguity requires the residues to miss zero or $L-1$, so $\Prob(N>1)\le2(1-1/L)^m$. Combined with \eqref{eq:conditional-excess-upper} and \eqref{eq:minimax-multiplier}, this gives
\[
 0\le\Pi_m(\varepsilon)\le\frac{(L-1)^2}{L^2\varepsilon^2}(1-1/L)^m
 \qquad(m\varepsilon\ge4).
\]
Thus the penalty decays exponentially on a fixed domain, while attaining the floor can require logarithmic cost. At a distance $0<d=\varepsilon-\underline\varepsilon\le1/2$ above the floor, the cost is at most $\log(2/d)$: choose the lower median in the oriented arc and randomize uniformly over its $2\lfloor dL\rfloor+1$ neighboring actions. This rule commutes with rotations, and the $1/L$-Lipschitz property of $g_D$ gives the required risk at every target.
\end{remark}

%% file: H_generalization.tex
\FloatBarrier
\section{Generalization at decreasing prediction risk}\label{app:sharp-generalization}

We prove Theorem~\ref{mthm:sharp-generalization} by calculating the training loss under the law selected from the same observations. This dependence is described through the extremes, which determine both the selected law and the conditional distribution of the remaining training points.

The proof first averages the losses on the continuous circle, then transfers the result to the finite grid and matches the risk. The bounds are uniform for $m\ge8$ and $1\le\lambda\le m/2$, which allows the risk to decrease as the sample grows. At fixed risk, constants may instead depend on a compact multiplier set $K\subset(0,\infty)$. We write $C_0$ for such a constant; its value may change from line to line.

\subsection{Training loss conditioned on the extremes}

At target zero, write $Z_i=T_i+H_i$ with independent uniform $T_i\in[0,1)$ and independent fair bits $H_i\in\{0,1\}$ that select the half-circle. The extremes $u=\min T_i$ and $v=\max T_i$ determine the consistent interval $[v-1,u]$, its width $W=1-v+u$ and its center $C=(u+v-1)/2$. The joint density of the width and the center is $m(m-1)(1-w)^{m-2}$ for $0<w<1$, $|c|<w/2$, so $W\sim\operatorname{Beta}(2,m-1)$ and the center is conditionally uniform.

In coordinates centered at $C$, write $x\in[-1,1]$ and put $r=|x|$. An action inside the consistent interval fits every training label. In the middle region it misclassifies one extreme, while the other $m-2$ observations remain conditionally uniform between the extremes, and inside the antipodal interval all labels are wrong. These regions give the conditional mean empirical loss $e_{m,w}$, and averaging over the possible targets gives the posterior loss $g_w$:
\begin{equation}\label{eq:sharp-gen-losses}
\begin{aligned}
g_w(r)&=\begin{cases}
w/4+r^2/w,&r\le w/2,\\
r,&w/2\le r\le1-w/2,\\
1-w/4-(1-r)^2/w,&r\ge1-w/2,
\end{cases}\\
e_{m,w}(r)&=\begin{cases}
0,&r<w/2,\\
m^{-1}+\dfrac{m-2}{m}\dfrac{r-w/2}{1-w},&w/2<r<1-w/2,\\
1,&r>1-w/2.
\end{cases}
\end{aligned}
\end{equation}
The endpoints have measure zero and may be disregarded. Write $q_w$ for the density proportional to $e^{-\lambda g_w(|x|)}$. Averaging over the center gives $\E[d_2(C+x,0)\mid W=w]=g_w(|x|)$, where $d_2$ is the distance on the circle of circumference two, and hence
\[
 G_m(\lambda)=\E_W\int q_w(x)(g_w-e_{m,w})(|x|)\,dx.
\]
This identity is used only after averaging over records; the true and posterior losses need not agree for an individual record.

\subsection{Cancellation in the expected gap}

The average is evaluated by replacing $q_w$ with the centered oracle density $q_0(x)=e^{-\lambda|x|}/(2Z_0)$, where $Z_0=(1-e^{-\lambda})/\lambda$ and $\rho_\infty(\lambda)=1/\lambda-1/(e^\lambda-1)$. The perturbation $\delta_w=g_w-|x|$ is confined to the two corners, with maximum magnitude $w/4$ and integral absolute magnitude $w^2/6$. With $\phi=e^{-\lambda\delta_w}$ and $\mu=\E_{q_0}\phi$, the bounds $q_0\le C_0\lambda$ and $\mu\ge e^{-\lambda w/4}$ give
\[
 \|q_w-q_0\|_1\le C_0\lambda^2w^2e^{\lambda w/2}.
\]
The beta density controls the exponential factor even for wide intervals:
\begin{equation}\label{eq:sharp-gen-weighted-moments}
 \E[W^ke^{\lambda W/2}]
 \le m^2\int_0^\infty w^{k+1}e^{-mw/2}\,dw
 =\frac{2^{k+2}(k+1)!}{m^k},\qquad m\ge8,\quad1\le\lambda\le m/2.
\end{equation}
The inequality uses $m-2-\lambda/2\ge m/2$. On $w\le1/2$ the loss difference is bounded by $C_0(w+m^{-1})$, so multiplying by the density error and averaging with \eqref{eq:sharp-gen-weighted-moments} gives a replacement error $O(\lambda^2m^{-3})$ on these intervals. The remaining tail is treated below.

To integrate the loss difference under $q_0$, observe that in the middle region the empirical loss has slope $A=(m-2)/[m(1-w)]$ and the posterior loss has slope one. With $t=1-A$, extending this affine difference across the circle gives $t(\rho_\infty-1/2)$, and the correction for the two corners is
\[
 2\int_0^{w/2}[q_0(r)-q_0(1-r)]
       [w/4+r^2/w+t(1/2-r)]\,dr.
\]
At the endpoints the density difference is $B=q_0(0)-q_0(1)=\lambda/2$, and keeping this value constant in the integral gives $B(w^2/3+tw/2-tw^2/4)$. The derivative of the density difference is bounded by $C_0\lambda^2$, and $|t|\le C_0(w+m^{-1})$ for $w\le1/2$. The retained terms are
\[
 t(\rho_\infty-1/2)+B(w^2/3+tw/2),
\]
and the remainder, including the density replacement, is $O(\lambda^2(w^3+w^2/m)e^{\lambda w/2})$.

The cancellation occurs here: beta integration gives $\E t=0$, which removes the leading affine term. The surviving averages are $\E W^2=6/[(m+1)(m+2)]$ and $\E(tW)=-2/[m(m+1)]$.

To complete the average, we use the tail probability $(m+1)2^{-m}$ and $\E[A\mathbf1_{\{W>1/2\}}]=2m\,2^{-m}$. Bounding the true gap by one and the retained terms by $C_0(1+\lambda)(1+A)$ places the tail within the same remainder, and combining the estimates gives
\begin{equation}\label{eq:sharp-gen-fixed-lambda}
 G_m(\lambda)=\frac\lambda2\,\frac{m-2}{m(m+1)(m+2)}+O(\lambda^2m^{-3})
 =\frac\lambda{2m^2}+O(\lambda^2m^{-3}).
\end{equation}
On a fixed $K$ the error is $O_K(m^{-3})$.

\subsection{Uniform control of the prediction risk}

To use the gap expansion at a prescribed prediction risk, we must locate the multiplier, which requires a risk estimate that is uniform in the growing multiplier. Write $R_w(\lambda)=\E_{q_w}g_w$ for the risk at width $w$ and $R_m(\lambda)=\E_WR_W(\lambda)$. To avoid losing a factor of $\lambda$ through total variation, we center the risk difference at $\rho=\rho_\infty(\lambda)$:
\[
 R_w(\lambda)-\rho=\E_{q_w}\delta_w+
              \frac{\operatorname{Cov}_{q_0}(|x|,\phi)}\mu.
\]
The first term is bounded by $C_0\lambda w^2e^{\lambda w/2}$. For the covariance only the corners matter, because $\phi=1$ elsewhere. With $|\phi-1|\le\lambda|\delta_w|e^{\lambda w/4}$ and $\rho\le1/\lambda$, the expectation $\E_{q_0}[(|x|+\rho)|\delta_w|]$ is bounded by $C_0(w^2+\lambda w^3)$ on the near corner and by $C_0\lambda w^2e^{-\lambda(1-w/2)}\le C_0w^2$ on the far corner.

Averaging with \eqref{eq:sharp-gen-weighted-moments} and adding the bounded-loss tail gives
\begin{equation}\label{eq:sharp-gen-uniform-risk}
 R_m(\lambda)=\rho_\infty(\lambda)+O(\lambda/m^2).
\end{equation}
On a fixed $K$ the error is $O_K(m^{-2})$.

\subsection{Grid approximation and risk matching}

These estimates are transferred to the grid by coupling the inputs to $Z_i^L=\lfloor LT_i\rfloor/L+H_i$, which preserves their labels at target zero. With $R_i=\lfloor LT_i\rfloor$, the discrete posterior starts at $\ell_L=(R_{\max}-L+1)/L$ and has $N=L-R_{\max}+R_{\min}$ points. A common auxiliary uniform variable $U_0$ couples the posterior targets $v-1+wU_0$ and $\ell_L+\lfloor NU_0\rfloor/L$ within $3/L$. Flooring the action adds at most $1/L$, so the potentials differ by at most $4/L$.

Every posterior potential is circularly 1-Lipschitz, so integrating around its minimum bounds the action density by $\lambda/[2(1-e^{-\lambda})]$. The potential error gives normalized density ratios between $e^{-8\lambda/L}$ and $e^{8\lambda/L}$, so the selected law changes by $O(\lambda/L)$ in total variation for $\lambda\ge1$, $L\ge16\lambda$.

For the losses, rounding the population loss costs at most $1/L$, and each training indicator changes only within $2/L$ of an input or its antipode, a set of length at most $8/L$. Applying the same conditional density bound to the data-dependent action and averaging the indicators introduces no factor of $m$. Hence, with $R_{m,L}$ and $G_{m,L}$ denoting the risk and the gap on the grid of $2L$ points,
\begin{equation}\label{eq:sharp-gen-grid}
 |R_{m,L}(\lambda)-R_m(\lambda)|+
 |G_{m,L}(\lambda)-G_m(\lambda)|\le C_0\lambda/L.
\end{equation}
On a fixed $K$ the bound is $O_K(L^{-1})$. In exact finite-grid sums both differences scale as $\lambda/L^2$.

It remains to match the risk. At fixed risk, uniform convergence brackets the unique multiplier $\lambda_m$ near $\lambda_\infty$. Since $\rho_\infty'$ is bounded away from zero there, $\lambda_m=\lambda_\infty+O_\varepsilon(m^{-2}+L^{-1})$, and substitution in \eqref{eq:sharp-gen-fixed-lambda} and \eqref{eq:sharp-gen-grid} proves the fixed-risk claim.

For decreasing risk, we use $\lambda_\infty=\lambda_\infty(\varepsilon)=\rho_\infty^{-1}(\varepsilon)\sim1/\varepsilon$ and set $a_{m,L}=m^{-2}+L^{-1}$. Under $m\varepsilon\to\infty$ and $L/m^2\to\infty$, the uniform bounds apply on $[\lambda_\infty/2,2\lambda_\infty]$ and $\lambda_\infty^2a_{m,L}\to0$. The endpoint risks divided by $\varepsilon$ tend to two and to one-half, which brackets $\lambda_m$. The mean value theorem and the bound $-\rho_\infty'\ge c/\lambda_\infty^2$ on this interval, with an absolute constant $c>0$, then give
\[
 \lambda_m=\lambda_\infty\{1+O(\lambda_\infty^2a_{m,L})\},\qquad
 G_{m,L}(\lambda_m)=\frac{\lambda_\infty}{2m^2}
       \left\{1+O\left(\frac{\lambda_\infty}{m}+\frac{m^2}{L}\right)\right\}.
\]
Since $\varepsilon\lambda_\infty\to1$, the claimed equivalent follows, and rotation extends it to every target. The argument uses the uniform estimates directly; an explicit remainder with $1/\varepsilon$ in place of $\lambda_\infty$ would also retain the correction $\lambda_\infty/(e^{\lambda_\infty}-1)$.

\subsection{Stability under approximate optimization}

\begin{proposition}[Stability of the gap]\label{prop:stability}
Let $\underline\varepsilon_{m,L}<\varepsilon<1/2$ and $\zeta\ge0$. Let a proper learner select its law $Q_{D,U}$ with coins $U$ that are conditionally independent of the target given the record, by a rule whose distribution commutes with rotations of the record. Suppose that $R_s(Q)\le\varepsilon$ and $K_s(Q)\le\mathcal C_m(\varepsilon)+\zeta$ at every target. Then, at every target,
\[
 |\overline G_s(Q)-\overline G_s(Q^*)|\le\sqrt{2\zeta},\qquad
 0\le\varepsilon-R_s(Q)\le\zeta/\lambda_m .
\]
\end{proposition}
\begin{proof}
Write $R(Q)$ and $K(Q)$ for the averages of $R_s(Q)$ and $K_s(Q)$ over a uniform target prior. Since the coins are conditionally independent of the target, $\E[r_S(a)\mid D,U]=g_D(a)$. Applying the Gibbs identity \eqref{eq:Gibbs-identity} to each posterior loss and averaging gives
\[
 \E\KL(Q_{D,U}\Vert Q_D^*)
   =K(Q)-\mathcal C_m+\lambda_m(R(Q)-\varepsilon)\le\zeta.
\]
By equivariance, the expectation on the left and the risk $R_s(Q)=R(Q)$ are the same at each target. Since the gap integrand lies in $[-1,1]$, Pinsker's and Jensen's inequalities give the first claim. The same identity gives $\lambda_m(\varepsilon-R(Q))\le K(Q)-\mathcal C_m\le\zeta$.
\end{proof}

Both the decreasing-risk gap and $R_s(Q)\sim\varepsilon$ are therefore preserved when $\zeta=o(m^{-4}\varepsilon^{-2})$. One may take the rational value $\zeta=m^{-4}$ as $\varepsilon\to0$, which retains a polynomial inverse; at fixed risk, $\zeta=o(m^{-4})$ suffices. These are proper-loss guarantees in exponent coordinates; Corollary~\ref{cor:quantum-gap} adds the operational decoding errors.

\subsection{The noisy-midpoint comparison}

We compare these rates with those of a simpler rule, which centers $q_0$ at the interval midpoint $C$, the uniform-location Pitman estimate \citep{KYBM13}.

\begin{proposition}[Noisy midpoint]\label{prop:midpoint}
On the continuous circle, let the midpoint rule draw its action from the density $q_0(\cdot-C)$ with multiplier $\lambda$. Fix $\varepsilon\in(0,1/2)$ and $m>1/(2\varepsilon)-1$, let $\widetilde\lambda_m$ be the multiplier at which the rule's risk equals $\varepsilon$, and write $q_{\widetilde\lambda_m}$ for $q_0$ at that multiplier. The gap and cost of the calibrated rule satisfy
\[
 \overline G_m^{\rm mid}=\frac{\lambda_\infty}{2m^2}+O_\varepsilon(m^{-3}),\qquad
 K_m^{\rm mid}-\kappa_\infty(\varepsilon)
       =\frac{\lambda_\infty^2}{4m^2}+O_\varepsilon(m^{-3}),
\]
where $\kappa_\infty$ is the continuous known-target cost. The cost exceeds the continuous optimum at the same risk by $\E_W\KL(q_{\widetilde\lambda_m}\Vert q_W^*)\ge0$, where $q_W^*$ is the optimal density.
\end{proposition}
\begin{proof}
The preceding gap calculation already uses this density, so \eqref{eq:sharp-gen-fixed-lambda} holds for the midpoint rule at each fixed multiplier. The center has variance $V_m=1/[2(m+1)(m+2)]$ and, after integrating the corners,
\[
 R_m^{\rm mid}(\lambda)=\rho_\infty(\lambda)+\lambda V_m/2+O_K(m^{-3}).
\]
Translation leaves the cost $k(\lambda)=-\lambda\rho_\infty(\lambda)-\log Z_0$ of the rule unchanged. With $k'=-\lambda\rho_\infty'$, calibrating the law to the fixed risk gives both expansions. At equal risk, the Gibbs identity identifies the midpoint's excess over the exact optimum as the stated expected divergence.
\end{proof}

A simple calibrated rule therefore attains both leading coefficients on the continuous circle, and the exact optimum certifies its cost to the stated divergence.

\subsection{Confidence for laws and sampled predictors}

\begin{proposition}[Confidence for the returned law]\label{prop:confidence}
Let $\underline\varepsilon_{m,L}<\varepsilon<\bar\varepsilon<1/2$, and let a proper learner satisfy the risk and cost hypotheses of Corollary~\ref{cor:localized-generalization} at risk $\varepsilon$ with tolerance $\zeta$. Put
\[
 J_M(\varepsilon,\bar\varepsilon)=\kappa_M(\bar\varepsilon)-\kappa_M(\varepsilon)
                +\lambda_{\rm or}(\varepsilon)(\bar\varepsilon-\varepsilon)>0.
\]
Then, at every target,
\begin{equation}\label{eq:sharp-gen-law-confidence}
 \Prob_{D,U\mid s}\{r_s(Q_{D,U})>\bar\varepsilon\}
 \le\frac{\Pi_m(\varepsilon)+\zeta}{J_M(\varepsilon,\bar\varepsilon)}.
\end{equation}
\end{proposition}
\begin{proof}
The quantity $J_M$ is the divergence from the risk-$\bar\varepsilon$ oracle law to the risk-$\varepsilon$ oracle law. By the Gibbs identity at the two risks, any law $q$ with $r_s(q)\ge\bar\varepsilon$ has divergence at least $J_M$ to the risk-$\varepsilon$ oracle law: the remaining terms are a nonnegative KL and $[\lambda_{\rm or}(\varepsilon)-\lambda_{\rm or}(\bar\varepsilon)][r_s(q)-\bar\varepsilon]\ge0$. The claim follows from Markov's inequality applied to $\KL(Q_{D,U}\Vert P_s^{\rm or})$, whose expectation is at most $\Pi_m(\varepsilon)+\zeta$ by \eqref{eq:localized-identity}.
\end{proof}

Only the risk and cost hypotheses are needed, without equivariance. If $\bar\varepsilon=(1+c)\varepsilon$ with fixed $c>0$, then $J_M\to c-\log(1+c)$ as $\varepsilon\to0$ and $L\varepsilon\to\infty$. This controls the probability of returning a law whose average risk exceeds the budget by that factor.

For a single sampled threshold, take the smaller budget $\varepsilon=\bar\varepsilon\delta\le1/4$, with $m\bar\varepsilon\delta\ge8$, and apply Markov's inequality. The risk is then at most $\bar\varepsilon$ with probability at least $1-\delta$ for either the returned law or a sampled threshold, at information benchmark $\mathcal C_m(\bar\varepsilon\delta)$.

%% file: D_general.tex
\FloatBarrier
\section{Posterior variance and localization}\label{app:general}\label{sec:general}

We extend the variance mechanism beyond uniform consistent intervals, retaining the circular loss and equivariant observation models of Appendix~\ref{sec:remote}. A counterexample rules out a variance-only claim, and the localization and tail conditions that exclude this counterexample permit the same coefficient.

\subsection{The contribution of distant posterior mass}\label{sec:gp-notation}

Uncertainty is measured by $v_d=\E d_M(S,S')^2/(2L^2)$ for independent posterior draws $S,S'\sim\pi_d$. On an arc of at most $L+1$ points, this equals the lifted variance $\Var(\widetilde S/L)$, where $\widetilde S$ is the position of $S$ in integer coordinates along the arc; elsewhere we use it as a circular variance. We write $w_d=k/L$ for the width of a shortest support arc of $k+1$ points.

\begin{figure}[htbp]
\centering
\includegraphics[width=0.86\linewidth]{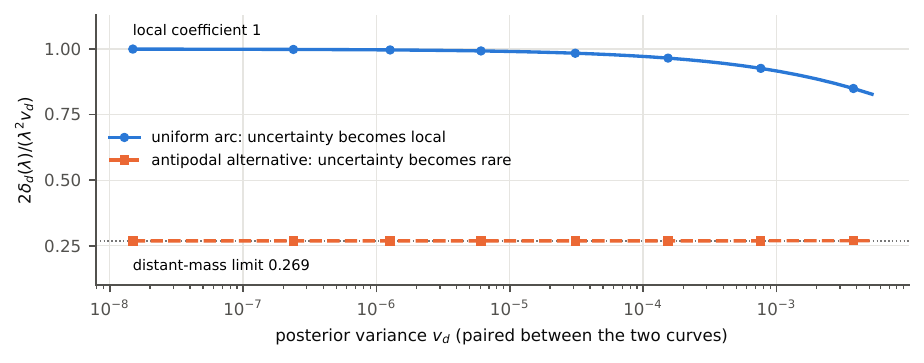}
\caption{Conditional log-partition gap at $L=4096$ and $\lambda=4$ for uniform arcs and antipodal two-point posteriors paired at identical $v_d$. Short arcs give a normalized gap close to one; the rare antipodal alternative approaches about $0.269$, as predicted by \eqref{eq:distant-mass}. These are exact finite-domain evaluations, not fitted asymptotics.}
\label{fig:localization}
\end{figure}

To test whether small variance is sufficient, consider an experiment that reports the target with probability $1-p$ and its antipode with probability $p$. After translation, the posterior is $(1-p)\delta_0+p\delta_L$, with variance $v_d=p(1-p)$ and mean loss $g_d(a)=p+(1-2p)r_0(a)$. As $p\to0$,
\begin{equation}\label{eq:distant-mass}
 \begin{aligned}
 \delta_d(\lambda)&=\lambda p-\Phi_M(\lambda)+\Phi_M((1-2p)\lambda),\\
 \frac{2\delta_d(\lambda)}{\lambda^2v_d}
 &\longrightarrow\frac{2(1-2\rho_M(\lambda))}{\lambda}\ne1.
 \end{aligned}
\end{equation}
A short arc must therefore capture the variance as well as the probability mass. Figure~\ref{fig:localization} illustrates the coefficient mismatch.

\subsection{The local variance expansion}\label{sec:gp-local}

The starting point is the second-order log-partition expansion \citep{WJ08} for one record. Because the expansion is averaged later, its error is controlled relative to the variance, including for unusual records. With $Y_a=-\lambda(r_S(a)-g_d(a))$, translation invariance gives
\begin{equation}\label{eq:gp-mgf}
 \frac{Z_M(\lambda)}{Z_d(\lambda)}
 =\sum_aQ_d^\lambda(a)\E e^{Y_a},\qquad \E Y_a=0.
\end{equation}
Since $Y_a$ is centered, the linear term vanishes, and Taylor's formula gives $\E e^{Y_a}-1=\E[Y_a^2\psi(Y_a)]$, where
$\psi(y)=\int_0^1(1-u)e^{uy}\,du$ lies between $e^{-|y|}/2$ and $e^{|y|}/2$.
The bounds $\Var(r_S(a))\le v_d$ and $|r_S(a)-g_d(a)|\le g_d(S)$ follow from the triangle inequality, and the Taylor error is collected in
\[
 \Xi_d(\lambda)=\E[g_d(S)^2(e^{\lambda g_d(S)}-1)].
\]
These estimates give the upper bounds
\begin{align}
 \delta_d(\lambda)&\le\log\left(1+\frac{\lambda^2}{2}[v_d+\Xi_d(\lambda)]\right),\label{eq:gp-U1}\\
 \delta_d(\lambda)&\le\min\left\{
   \log\left(1+e^{\lambda w_d}\frac{\lambda^2v_d}{2}\right),
   \frac{\lambda^2}{8}\min(w_d,1)^2\right\}.\label{eq:gp-U2}
\end{align}
The second line also uses $|Y_a|\le\lambda w_d$ and Hoeffding's range bound \citep{Hoe63}.

For a matching lower bound, we retain the actions whose loss is linear across a short arc. Let $J=\{x_0,\ldots,x_0+k\}$, $k\le L$, and write $|J|=k/L$, $\bar\pi_d(J)=1-\pi_d(J)$ and
$v_d(J)=\pi_d(J)\Var(\widetilde S/L\mid S\in J)$ (zero if $\pi_d(J)=0$). The endpoint $x_0$ is an admissible action whose loss is affine on $J$, so the law of total variance gives $v_d(J)\le\Var(r_S(x_0))\le v_d$.
Let $t_d(J,\lambda)$ be the Gibbs mass of the actions with neither $a$ nor $a+L$ in the interior of $J$; their loss is affine on $J$. With $b_J=\lambda(|J|+\bar\pi_d(J))$, Taylor's formula again gives
\begin{align}
 \delta_d(\lambda)&\ge\log\left(1+t_d(J,\lambda)e^{-b_J}\frac{\lambda^2v_d(J)}2\right),\label{eq:gp-L}\\
 t_d(J,\lambda)&\ge1-(1+\lambda)|J|e^{b_J}.\label{eq:gp-t}
\end{align}
On $J$ the centered loss is $\pm\widetilde S/L+\varsigma_a$ for a constant $\varsigma_a$, with $|Y_a|\le b_J$ and restricted second moment at least $v_d(J)$. The mass bound follows by excluding at most $2L|J|$ actions and using $Z_d\ge e^{-b_J}Z_M$ and $Z_M^{-1}\le1+\lambda$.

When the support itself is a short arc, it can be taken as $J$. Then $v_d(J)=v_d$ and $\bar\pi_d(J)=0$, so \eqref{eq:gp-U2}--\eqref{eq:gp-t} agree to leading order when $(1+\lambda)w_d\to0$. The same finite inequalities, with $v_d\le w_d^2/4$ and $x(1-x/2)\le\log(1+x)\le x$, also give bounds after averaging over uniformly bounded widths. Allowing rare records with wider support requires control of where the total variance lies.

\subsection{Averaging under variance-weighted localization}\label{sec:gp-principle}

To account for rare records, each record is weighted by its contribution to the posterior variance:
\[
 \widetilde\Prob(d)=\frac{\Prob(d)v_d}{\E v_D},
 \qquad
 \Theta_d=\frac{2\delta_d}{\lambda^2v_d}.
\]
For $\E v_D>0$, the normalized mean gap is then $\widetilde\E\Theta_D$. Zero-variance records are omitted because their posteriors are point masses and their gaps are zero.

Table~\ref{tab:localization-conditions} states the required conditions. In H1 we choose arcs $J_D$; every probabilistic limit and uniform-integrability statement refers to $\widetilde\Prob$ along the sequence of experiments. For the constrained comparison, let
$\bar\chi=1-\sech(2\lambda_{\rm or}/L)+\sigma(\lambda_{\rm or})^2$,
where $\sigma(x)=x/(2\sinh(x/2))$.

\begin{table}[H]
\centering\small
\begin{tabular}{@{}p{0.07\linewidth}p{0.55\linewidth}p{0.32\linewidth}@{}}
\toprule
 & Condition & Role\\
\midrule
H1 & $(1+\lambda)(|J_D|+\bar\pi_D(J_D))\to0$ and $v_D(J_D)/v_D\to1$ & A short arc captures the mass and the variance.\\[3pt]
H2 & $\Xi_D(\lambda)/v_D\to0$; the family $\min\{\Xi_D(\lambda),w_D^2/4\}/v_D$ is uniformly integrable & Rare records cannot dominate the expansion error.\\[3pt]
H3 & $1-\bar\chi>0$ eventually and $\lambda_{\rm or}^2\E v_D/(1-\bar\chi)\to0$ & Curvature controls the change in multiplier.\\
\bottomrule
\end{tabular}
\caption{Conditions for the variance principle. We use H1--H2 at a common multiplier and H3 to compare procedures at the same risk.}
\label{tab:localization-conditions}
\end{table}

\begin{theorem}[Posterior-variance principle under circular loss]\label{thm:general-principle}
Consider equivariant experiments as in Appendix~\ref{sec:remote}, with $\E v_D>0$.

\noindent(i) If H1--H2 hold at multipliers $\lambda>0$, then
$\Delta_{\mathcal X}(\lambda)=(1+o(1))\lambda^2\E v_D/2$.

\noindent(ii) For errors $\varepsilon\in(0,1/2)$, possibly varying along the sequence, suppose H1--H2 hold at $2\lambda_{\rm or}$ and H3 holds. Eventually the floor is below $\varepsilon$, $\lambda_{\mathcal X}<2\lambda_{\rm or}$, and
\[
 \Pi_{\mathcal X}(\varepsilon)
 =(1+o(1))\frac{\lambda_{\rm or}^2}2\E v_D
 =(1+o(1))\frac{\kappa_M'(\varepsilon)^2}2\,\E v_D.
\]
If also $\varepsilon\to0$ and $L\varepsilon\to\infty$, this equals $(1+o(1))\E v_D/(2\varepsilon^2)$.

\noindent(iii) Under H1 at $2\lambda_{\rm or}$, H3 follows whenever $\liminf(1-\bar\chi)>0$. In particular this holds if $\limsup\varepsilon<1/2$ and $L\varepsilon\to\infty$.
\end{theorem}

\begin{proof}
The first step is to prove $\widetilde\E\Theta_D\to1$. For the lower deficit, using $v_d(J)\le|J|^2/4$ in \eqref{eq:gp-L} together with $\log(1+x)\ge x(1-x/2)$ gives
\[
 \Theta_d\ge\frac{v_d(J)}{v_d}
 [1-(1+\lambda)|J|e^{b_J}]_+e^{-b_J}(1-b_J^2/16)_+.
\]
By H1 and $(1-\Theta_D)_+\le1$, this deficit vanishes in expectation. In the other direction, \eqref{eq:gp-U1}--\eqref{eq:gp-U2} give
$ (\Theta_D-1)_+\le U_D:=\min\{\Xi_D(\lambda),w_D^2/4\}/v_D$.
Under H2 the expectation vanishes by uniform integrability, which proves (i).

For (ii) the risks must be matched. Let $\bar\lambda=2\lambda_{\rm or}$ and $\gamma(\lambda)=\lambda^2\E v_D/2$. The lower factor in the proof of (i) is nonincreasing in $\lambda$, and the upper control $U_D$ is nondecreasing because $\Xi_d(\lambda)$ is, while the weighted measure does not depend on $\lambda$. Hence (i) holds uniformly over $0<\lambda\le\bar\lambda$. With $j$ the index of the experiment in the sequence,
$e_j:=\sup_{0<\lambda\le\bar\lambda}|\Delta_{\mathcal X}(\lambda)/\gamma(\lambda)-1|\to0$.

The curvature argument of Lemma~\ref{lem:oracle-curvature} on $[\lambda_{\rm or},2\lambda_{\rm or}]$ gives
\begin{equation}\label{eq:gp-curv}
 \Gamma_\varepsilon(\lambda_{\rm or}(1+\theta))
 \ge(1-\bar\chi)[\theta-\log(1+\theta)]
 \ge(1-\bar\chi)\theta^2/4\quad(0\le\theta\le1).
\end{equation}
This uses \eqref{eq:oracle-second-derivative} and $1-\bar\chi>0$, without the lemma's restriction $\varepsilon\le1/4$. By concavity and $\Delta_{\mathcal X}(\lambda_{\rm or})\ge0$,
\[
 \mathcal V_{\mathcal X}'(\bar\lambda)
 \le\varepsilon-
 \frac{\Gamma_\varepsilon(\bar\lambda)-\Delta_{\mathcal X}(\bar\lambda)}{\lambda_{\rm or}}.
\]
The numerator is at least $(1-\bar\chi)(1-\log2)-2(1+e_j)\lambda_{\rm or}^2\E v_D$, which is eventually positive by H3. This establishes feasibility and $\lambda_{\mathcal X}<\bar\lambda$.

The lower bound $(1-e_j)\gamma(\lambda_{\rm or})$ follows from \eqref{eq:gp-sandwich}. For the upper bound, the completed-square argument of Appendix~\ref{sec:sharp-multiplier} with $A=(1+e_j)\gamma(\lambda_{\rm or})$ and $B=(1-\bar\chi)/4$ gives $\Pi_{\mathcal X}\le A/(1-A/B)$ when the multiplier increases, and $\Pi_{\mathcal X}\le A$ otherwise. Since H3 gives $A/B\to0$, this proves (ii). The slope form follows from \eqref{eq:kappa-M} and the small-risk limit from Lemma~\ref{lem:oracle-curvature}(i).

It remains to establish the sufficient condition for H3. Under H1, $\bar\lambda^2v_D(J_D)\le(\bar\lambda|J_D|)^2/4\to0$ and $v_D(J_D)/v_D\to1$ in the weighted law. For any $\upsilon>0$,
\[
 \bar\lambda^2\E v_D\le\upsilon+
 \bar\lambda^2\E v_D\,\widetilde\Prob(\bar\lambda^2v_D>\upsilon).
\]
The probability vanishes, giving $\lambda_{\rm or}^2\E v_D\to0$. If $\limsup\varepsilon<1/2$ and $L\varepsilon\to\infty$, then also $\lambda_{\rm or}/L\to0$. Using $0\le\rho_\infty(\lambda)-\rho_M(\lambda)\le\lambda/(6L^2)$, choose $c_0>0$ with $\rho_\infty(c_0)>\limsup\varepsilon$ and hence $\lambda_{\rm or}>c_0$ eventually. Therefore $\liminf(1-\bar\chi)\ge1-\sigma(c_0)^2>0$, which proves (iii).
\end{proof}

\subsection{Verification for cyclic thresholds}\label{sec:gp-sufficient}

Conditions H1--H2 follow from $(1+\lambda)w_D\to0$ in weighted probability and uniform integrability of $w_D^2/v_D$; for example, $w_D^2\le Kv_D$ suffices for the latter. For H1, take a shortest support arc; it captures all mass and variance on $\{w_D\le1\}$, whose complement has vanishing weight. Since $g_D(S)\le w_D$, and $\E g_D(S)^2\le2v_D$ by Jensen's inequality,
\[
 \Xi_D(\lambda)\le2(e^{\lambda w_D}-1)v_D,\qquad
 \frac{\min\{\Xi_D,w_D^2/4\}}{v_D}\le\frac{w_D^2}{4v_D}.
\]
These inequalities give the required localization and tail control.

Cyclic thresholds with $L\ge m\ge2$ have $v_D=(N^2-1)/(12L^2)$ and $w_D=(N-1)/L$, and hence $w_D^2\le12v_D$. By Lemma~\ref{lem:moment-bounds},
\[
 \widetilde\E w_D
 =\frac{\E[(N-1)(N^2-1)]}{L\E(N^2-1)}
 \le\frac8{m+3}+\frac4L\le\frac{12}m.
\]
This uses $L\E(N^2-1)\ge3L^3/((m+1)(m+2))$ and bound (ii), averaged with \eqref{eq:version-moments}. Markov's inequality verifies localization when $m\to\infty$ and $\lambda/m\to0$. We thus recover $\Delta_m=(1+o(1))(\lambda/m)^2\beta$, with $\E v_D\sim1/(2m^2)$ if $L/m\to\infty$.

For the constrained problem, assume $m\varepsilon\to\infty$, $L/m\to\infty$ and $\limsup\varepsilon<1/2$. Then $L\varepsilon\to\infty$ and $(1+2\lambda_{\rm or})\widetilde\E w_D\to0$, so parts (ii)--(iii) give the full fixed-risk law of Theorem~\ref{mthm:law}, including errors above $1/4$, and its small-risk limit. Appendix~\ref{app:label-noise} verifies H1--H3 at fixed risk for independently flipped labels.

\begin{corollary}[Relation to noisy rate-dispersion]\label{cor:dispersion}
Let $\lambda^\star=\lambda_{\mathcal X}$, $A^\star\sim Q_D^{\lambda^\star}$ and $\Delta V=(\lambda^\star)^2\E\Var(r_S(A^\star)\mid D,A^\star)$, the conditional-variance term in the noisy rate-dispersion formula of \citet[eq.~(6)]{KV16}. Under the hypotheses of Theorem~\ref{thm:general-principle}(ii), $\Pi_{\mathcal X}=(1+o(1))\Delta V/2$.
\end{corollary}
\begin{proof}
First, $\lambda^\star/\lambda_{\rm or}\to1$, by \eqref{eq:gp-sandwich} and the uniform expansion below the oracle multiplier, and \eqref{eq:gp-curv} with H3 above it. The conditional variance averaged over the tilt lies between $t_d(J_d,\lambda^\star)v_d(J_d)$ and $v_d$. Their ratio tends to one in the weighted law and is bounded by one, because $v_d(J)\le v_d$, so bounded convergence proves the relation.
\end{proof}

%% file: I_label_noise.tex
\FloatBarrier
\section{The information penalty under label noise}\label{app:label-noise}

We verify the conditions of Theorem~\ref{thm:general-principle} at fixed risk for labels that are flipped independently with probability $\eta$. The new estimates are an exponential tail bound for the noisy posterior and a comparison showing that the expected posterior variance is nondecreasing in the flip rate, up to a fourth-moment term.

\subsection{Setting and result}\label{sec:noise-setting}

On $\mathbb Z_M$, $M=2L$, let $c_s(z)=\mathbf1\{(z-s)\bmod M<L\}$. We observe $m$ independent uniform inputs $X_i$ with labels $Y_i=c_s(X_i)\oplus B_i$, where the $B_i$ are independent Bernoulli($\eta$) variables, independent of the inputs, and $0<\eta<1/2$. The loss remains $r_s(a)=d_M(a,s)/L$, the disagreement with the clean target; the probability of misclassifying a fresh noisy label is $\eta+(1-2\eta)r_s(a)$, so a budget on $r_s$ is a budget on excess risk. Rotating the inputs preserves this experiment, so the reductions of Appendix~\ref{sec:remote} apply. We write $\mathcal C_m^\eta(\varepsilon)$ for the least worst-target expected cost $\E\KL(Q_D\Vert P)$ at risk $\varepsilon$ and $\Pi_m^\eta(\varepsilon)=\mathcal C_m^\eta(\varepsilon)-\kappa_M(\varepsilon)$ for its excess over the known-target cost.

With $\vartheta=\eta/(1-\eta)$ and $k_D(s)=\#\{i:c_s(X_i)\ne Y_i\}$, the posterior under a uniform target prior is $\pi_D(s)\propto\vartheta^{k_D(s)}$. As in Appendix~\ref{app:general}, $v_D=\E d_M(S,S')^2/(2L^2)$ for independent $S,S'\sim\pi_D$. We write $\E_\eta$ for the expectation over records when the flip rate must be displayed.

\begin{theorem}[Information penalty under label noise]\label{thm:noise}
Fix $\eta\in(0,1/2)$ and $\varepsilon\in(0,1/2)$. As $m\to\infty$ and $L/m\to\infty$,
\[
 \Pi_m^\eta(\varepsilon)=(1+o(1))\frac{\lambda_{\rm or}(\varepsilon)^2}{2}\,\E v_D
 \sim\frac{c(\eta)\,\lambda_{\rm or}(\varepsilon)^2}{2m^2}.
\]
Here $c(\eta)=\lim m^2\E v_D$ is the expected posterior variance of the limit experiment in Proposition~\ref{prop:limit}. It is finite, nondecreasing in $\eta$ and at least $c(0)=1/2$, the noiseless constant of Theorem~\ref{mthm:law}.
\end{theorem}

The proof occupies Appendices~\ref{sec:reduction}--\ref{sec:limit}. By rotation symmetry we take the target to be zero throughout and write
\[
 r(s)=\frac{d_M(s,0)}L,\qquad
 T_D(h)=\E_{\pi_D}\bigl[r(S)^2\mathbf1\{r(S)>h\}\bigr]\quad(h\ge0).
\]
We use two elementary facts repeatedly. First, the triangle inequality gives $d_M(S,S')/L\le r(S)+r(S')$ and hence $v_D\le2T_D(0)$. Second, since $T_D(0)\le h^2+T_D(h)$ and $h^2\pi_D(r>h)\le T_D(h)$,
\begin{equation}\label{eq:mass-times-second}
 T_D(0)\,\pi_D(r>h)\le2T_D(h),\qquad
 T_D(0)\,\mathbf1\{\pi_D(r>h)\ge1/2\}\le3T_D(h).
\end{equation}

\subsection{Reduction to two estimates}\label{sec:reduction}

We show that H1 and H2 follow from two estimates, proved in Appendices~\ref{sec:tail} and \ref{sec:lower}. With $\beta_\eta=2\sqrt{\eta(1-\eta)}<1$ and a constant $C_\eta$ depending only on $\eta$,
\begin{equation}\label{eq:two-estimates}
 \E T_D(h)\le\frac{C_\eta}{m^2}(1+mh)^2e^{-(1-\beta_\eta)mh/4}\quad(h\ge0,\ L\ge m\ge2),
 \qquad
 \liminf m^2\E v_D\ge\frac12 .
\end{equation}
Put $h_m=(\log m)^2/m$. Then $h_m\to0$ and $m^2\E T_D(h_m/4)\to0$, so $\E T_D(h_m/4)=o(\E v_D)$. We take $m$ large enough that $6h_m\le1$.

\paragraph{H1.} For a center $c$ and $h>0$, let $B(c,h)=\{s:d_M(s,c)\le hL\}$. Let $c_D$ be the first maximizer of $c\mapsto\pi_D(B(c,h_m))$ and take $J_D=B(c_D,3h_m)$, an arc determined by the record, with at most $L+1$ points and $|J_D|\le6h_m$. On the event $E_D=\{\pi_D(B(0,h_m/3))>1/2\}$, the arc $B(c_D,h_m)$ has mass above one half and therefore meets $B(0,h_m/3)$. Then $d_M(c_D,0)\le4h_mL/3$ and $B(0,h_m)\subset J_D$.

For an arc $J$ of at most $L+1$ points, lifted and circular distances agree on $J$, so
\[
 v_D(J)=\frac{\E\bigl[d_M(S,S')^2\mathbf1\{S,S'\in J\}\bigr]}{2L^2\,\pi_D(J)}
 \ge\frac{\E\bigl[d_M(S,S')^2\mathbf1\{S,S'\in J\}\bigr]}{2L^2},
\]
and $v_D(J)\le v_D$ by Appendix~\ref{sec:gp-local}. Hence
\[
 0\le v_D-v_D(J)\le\frac1{L^2}\E\bigl[d_M(S,S')^2\mathbf1\{S\notin J\}\bigr]
 \le2\,\E\bigl[(r(S)^2+r(S')^2)\mathbf1\{S\notin J\}\bigr].
\]
On $E_D$ the right side for $J=J_D$ is at most $2T_D(h_m)+2T_D(0)\pi_D(r>h_m)\le6T_D(h_m)$ by \eqref{eq:mass-times-second}. Off $E_D$ we use $v_D\le2T_D(0)\le6T_D(h_m/3)$, again by \eqref{eq:mass-times-second}. The same two cases bound the missing mass, weighted by the variance. Altogether
\[
 v_D-v_D(J_D)\le6\,T_D(h_m/3),\qquad
 v_D\,\bar\pi_D(J_D)\le6\,T_D(h_m/3).
\]
Dividing the expectations by $\E v_D$ shows that the nonnegative quantities $1-v_D(J_D)/v_D$ and $\bar\pi_D(J_D)$ vanish in expectation under the variance-weighted law, hence in weighted probability. For multipliers in a bounded set, $(1+\lambda)(|J_D|+\bar\pi_D(J_D))\to0$ in weighted probability. This is H1.

\paragraph{H2.} Jensen's inequality gives $\E_{\pi_D}g_D(S)^2\le2v_D$, and $g_D\le1$. Hence $\Xi_D(\lambda)\le2(e^\lambda-1)v_D$, so the family in H2 is bounded and uniformly integrable for bounded multipliers. For the limit, we split at $g_D(S)\le t$:
\[
 \Xi_D(\lambda)\le2(e^{\lambda t}-1)v_D+(e^\lambda-1)\E_{\pi_D}\bigl[g_D(S)^2\mathbf1\{g_D(S)>t\}\bigr].
\]
Since $g_D(S)\le r(S)+\E_{\pi_D}r$, the event $\{g_D(S)>t\}$ requires $r(S)>t/2$ or $\E_{\pi_D}r>t/2$, and $g_D(S)^2\le2r(S)^2+2T_D(0)$. The first case contributes at most $6T_D(t/2)$ by \eqref{eq:mass-times-second}. In the second, $T_D(0)\ge(\E_{\pi_D}r)^2>t^2/4$ together with $T_D(0)\le t^2/16+T_D(t/4)$ gives $T_D(0)<\tfrac43T_D(t/4)$, a contribution of at most $\tfrac{16}3T_D(t/4)$. Thus the last expectation is at most $12T_D(t/4)$. Taking $t=h_m$ and dividing by $\E v_D$ shows that $\Xi_D/v_D\to0$ in weighted probability. This is H2.

\paragraph{H3 and the conclusion.} At fixed $\varepsilon<1/2$ the multiplier $2\lambda_{\rm or}\le2/\varepsilon$ is bounded and $L\varepsilon\to\infty$, so part (iii) of Theorem~\ref{thm:general-principle} supplies H3. Part (ii) then gives $\Pi_m^\eta(\varepsilon)=(1+o(1))\lambda_{\rm or}^2\E v_D/2$, the first equality of Theorem~\ref{thm:noise}.

\subsection{The posterior tail}\label{sec:tail}

\begin{lemma}[Tail of the noisy posterior]\label{lem:tail}
Let $0<\eta<1/2$, $\beta_\eta=2\sqrt{\eta(1-\eta)}$ and $L\ge m\ge2$. There is a constant $C_\eta$ such that, for every $h\ge0$,
\[
 \E T_D(h)\le\frac{C_\eta}{m^2}(1+mh)^2e^{-(1-\beta_\eta)mh/4},
 \qquad
 \E\pi_D(r>h)\le C_\eta\,e^{-(1-\beta_\eta)mh/4},
 \qquad
 \E\,\E_{\pi_D}r(S)^4\le\frac{C_\eta}{m^4}.
\]
\end{lemma}
\begin{proof}
Write $U_i=X_i\bmod L$ and $\xi_i=1-2B_i$, so the $(U_i,\xi_i)$ are independent, $U_i$ is uniform on $\{0,\ldots,L-1\}$ and $\xi_i=\pm1$ with probabilities $1-\eta$ and $\eta$. For $1\le s\le L$, the thresholds $c_s$ and $c_0$ disagree exactly on inputs with $U_i<s$. Such an input adds one error to $c_s$ when its label is clean and removes one when it is flipped, so
\begin{equation}\label{eq:walk}
 k_D(s)-k_D(0)=\sum_{i=1}^m\xi_i\mathbf1\{U_i<s\}\qquad(1\le s\le L).
\end{equation}
For $s=-k$ with $1\le k<L$ the same formula holds with $L-1-U_i$ in place of $U_i$, so it suffices to treat $s>0$ and double the bound. Every start in the noiseless version arc $V(D)$, which has $N$ points, has $k_D=k_D(0)$. The normalizer of the posterior is therefore at least $N\vartheta^{k_D(0)}$.

Let $\ell=\lceil L/m\rceil\le2L/m$ and split $\{1,\ldots,L\}$ into blocks $I_j=\{s:j\ell<s\le(j+1)\ell\}$, $j\ge0$. Put $a_j=j\ell+1$ and let $n_j$ count the inputs with $a_j\le U_i\le a_j+\ell-2$. By \eqref{eq:walk}, every $s\in I_j$ has $k_D(s)-k_D(0)\ge k_D(a_j)-k_D(0)-n_j$. Since $\vartheta<1$,
\[
 \pi_D(I_j)\le\min\Bigl\{1,\frac\ell N\vartheta^{\,k_D(a_j)-k_D(0)-n_j}\Bigr\}
 \le\Bigl(\frac\ell N\Bigr)^{1/4}\vartheta^{(k_D(a_j)-k_D(0)-n_j)/4}.
\]
We take expectations with the Cauchy--Schwarz inequality. For the second factor, each input independently has $U_i<a_j$ with probability $p_j\ge j/m$, contributing $\E\vartheta^{\xi_i/2}=\beta_\eta$, or lies in the block range with probability $q_j<1/m$, contributing $\vartheta^{-1/2}$. Thus
\[
 \E\vartheta^{(k_D(a_j)-k_D(0)-n_j)/2}
 =\bigl(1-p_j(1-\beta_\eta)+q_j(\vartheta^{-1/2}-1)\bigr)^m
 \le\exp\bigl(-(1-\beta_\eta)j+\vartheta^{-1/2}-1\bigr).
\]
For the first factor, the coupling of Appendix~\ref{sec:exact} gives $N\ge\max\{1,L\Omega-1\}\ge L\Omega/2$ with $\Omega\sim\operatorname{Beta}(2,m-1)$, so $\ell/N\le4/(m\Omega)$ and
\[
 \E\Bigl(\frac\ell N\Bigr)^{1/2}\le2\,\E(m\Omega)^{-1/2}
 =\frac{2\,\Gamma(3/2)\Gamma(m+1)}{\sqrt m\,\Gamma(m+1/2)}\le2\,\Gamma(3/2)\sqrt{\frac{m+1}{m}}<\frac52 .
\]
Hence $\E\pi_D(I_j)\le C_0e^{-(1-\beta_\eta)j/2}$ with $C_0=\sqrt{5/2}\,\exp((\vartheta^{-1/2}-1)/2)$.

Every $s\in I_j$ has $r(s)\le(j+1)\ell/L\le2(j+1)/m$, and $I_j$ meets $\{r>h\}$ only if $j+1>hm/2$. Summing over blocks and both signs,
\[
 \E T_D(h)\le\frac{8C_0}{m^2}\sum_{j\ge hm/2-1}(j+1)^2e^{-(1-\beta_\eta)j/2},
 \qquad
 \E\pi_D(r>h)\le2C_0\sum_{j\ge hm/2-1}e^{-(1-\beta_\eta)j/2}.
\]
The first sum is at most a constant multiple of $(1+mh)^2e^{-(1-\beta_\eta)mh/4}$, and the second, which is geometric, of $e^{-(1-\beta_\eta)mh/4}$. The same argument with $r(s)^4\le16(j+1)^4/m^4$ and $h=0$ bounds the fourth moment by $(32C_0/m^4)\sum_{j\ge0}(j+1)^4e^{-(1-\beta_\eta)j/2}$.
\end{proof}

At $h=0$ the lemma gives the upper bound $m^2\E v_D\le2m^2\E T_D(0)\le2C_\eta$.

\subsection{Monotonicity in the flip rate}\label{sec:lower}

\begin{lemma}[Variance comparison across flip rates]\label{lem:lower}
Let $0\le\eta_1<\eta_2<1/2$ and $L\ge m\ge2$. Then
\[
 \E_{\eta_2}v_D\ge\E_{\eta_1}v_D-\frac{\pi^2}{24}\,\E_{\eta_1}\E_{\pi_D}\frac{d_M(S,S')^4}{L^4}.
\]
The last expectation is at most $120/[(m+1)(m+2)(m+3)(m+4)]$ if $\eta_1=0$ and at most $16C_{\eta_1}/m^4$ otherwise. In particular $\liminf m^2\E_\eta v_D\ge1/2$ for every $\eta\in(0,1/2)$ when $m\to\infty$ and $L/m\to\infty$.
\end{lemma}
\begin{proof}
In this proof, $\pi$ without a subscript is the circle constant. Place the starts on a circle of circumference $M$ in the plane, $x_s=(L/\pi)(\cos(\pi s/L),\sin(\pi s/L))$. Their squared chord lengths satisfy
\begin{equation}\label{eq:chord}
 |x_s-x_{s'}|^2=\frac{4L^2}{\pi^2}\sin^2\frac{\pi d_M(s,s')}{2L},
 \qquad
 d_M(s,s')^2-\frac{\pi^2d_M(s,s')^4}{12L^2}\le|x_s-x_{s'}|^2\le d_M(s,s')^2,
\end{equation}
where the bounds use $x^2(1-x^2/3)\le\sin^2x\le x^2$ for $0\le x\le\pi/2$. For a law $q$ on the starts let $u(q)=\sum_{s,s'}q(s)q(s')|x_s-x_{s'}|^2/(2L^2)$. Every signed $z$ with $\sum_sz_s=0$ satisfies $\sum_{s,s'}z_sz_{s'}|x_s-x_{s'}|^2=-2|\sum_sz_sx_s|^2\le0$, so $u$ is concave on the simplex. By \eqref{eq:chord},
\[
 u(\pi_D)\le v_D\le u(\pi_D)+\frac{\pi^2}{24}\,\E_{\pi_D}\frac{d_M(S,S')^4}{L^4}.
\]
Now draw the target from the uniform prior, let $D_1$ be a record with flip rate $\eta_1$, and let $D_2$ flip each label of $D_1$ again, independently with probability $(\eta_2-\eta_1)/(1-2\eta_1)$. Then $D_2$ is a record with flip rate $\eta_2$, and the target, $D_1$ and $D_2$ form a Markov chain, so $\pi_{D_2}=\E[\pi_{D_1}\mid D_2]$. Jensen's inequality gives $\E u(\pi_{D_2})\ge\E u(\pi_{D_1})$, and by rotation symmetry these expectations equal their values at any fixed target. Therefore
\[
 \E_{\eta_2}v_D\ge\E_{\eta_2}u(\pi_D)\ge\E_{\eta_1}u(\pi_D)
 \ge\E_{\eta_1}v_D-\frac{\pi^2}{24}\,\E_{\eta_1}\E_{\pi_D}\frac{d_M(S,S')^4}{L^4}.
\]
If $\eta_1=0$, the posterior is uniform on an arc of $N$ points, so $d_M(S,S')/L\le(N-1)/L<\Omega$ under the coupling of Appendix~\ref{sec:exact}, and $\E\Omega^4=120/[(m+1)(m+2)(m+3)(m+4)]$ by \eqref{eq:version-moments}. Otherwise $d_M(S,S')^4/L^4\le8(r(S)^4+r(S')^4)$ and Lemma~\ref{lem:tail} applies. Finally, $\E_0v_D=\E(N^2-1)/(12L^2)$, and $m^2\E_0v_D\to1/2$ by Lemma~\ref{lem:moment-bounds}(i). The first inequality with $\eta_1=0$ gives the last claim.
\end{proof}

Lemmas~\ref{lem:tail} and \ref{lem:lower} are the two estimates in \eqref{eq:two-estimates}. Together with Appendix~\ref{sec:reduction} they prove the first equality of Theorem~\ref{thm:noise} and the bounds $1/2\le\liminf m^2\E v_D\le\limsup m^2\E v_D\le2C_\eta$.

\subsection{The limit constant}\label{sec:limit}

In the coordinate $t=ms/L$, the inputs near the target become two unit-rate Poisson processes, and \eqref{eq:walk} becomes a marked walk.

\begin{proposition}[Limit experiment]\label{prop:limit}
Let $0<\eta<1/2$. Let $0<\tau_1^+<\tau_2^+<\cdots$ and $0<\tau_1^-<\tau_2^-<\cdots$ be the points of two independent unit-rate Poisson processes, with independent marks $\xi_i^\pm=\pm1$ of probabilities $1-\eta$ and $\eta$. Put $W(t)=\sum_{\tau_i^+<t}\xi_i^+$ for $t\ge0$ and $W(t)=\sum_{\tau_i^-<-t}\xi_i^-$ for $t<0$, and let $\mu$ be the random probability density proportional to $\vartheta^{W(t)}$. Then $c(\eta)=\E\Var_\mu$ is finite and
\[
 m^2\,\E v_D\longrightarrow c(\eta)\qquad(m\to\infty,\ L/m\to\infty).
\]
The function $c$ is nondecreasing on $(0,1/2)$ and $c(\eta)\ge1/2$. At $\eta=0$ the same construction gives the uniform density on $(-\tau_1^-,\tau_1^+)$, whose expected variance $\E(\tau_1^++\tau_1^-)^2/12=1/2$ is the noiseless limit of $m^2\E v_D$ in Appendix~\ref{sec:gp-sufficient}.
\end{proposition}
\begin{proof}
\emph{Truncation.} For $K\ge1$ and $m\ge2K$, let $\pi_D^K$ be the posterior conditioned on $B_K=B(0,K/m)$ and $v_D^K$ its variance functional. Then $\pi_D(B_K)^2v_D^K\le v_D$ and $v_D^K\le2K^2/m^2$, while the calculation in Appendix~\ref{sec:reduction} gives $v_D-\pi_D(B_K)^2v_D^K\le6T_D(K/m)$. Hence
\[
 |v_D-v_D^K|\le6T_D(K/m)+\frac{4K^2}{m^2}\pi_D(r>K/m),
 \qquad
 m^2\E|v_D-v_D^K|\le\epsilon_K
\]
by Lemma~\ref{lem:tail}, where $\epsilon_K=10C_\eta(1+K)^2e^{-(1-\beta_\eta)K/4}$ does not depend on $m$ or $L$.

\emph{Convergence at fixed $K$.} By \eqref{eq:walk}, $m^2v_D^K$ is the variance, in the coordinate $t$, of the law on the grid $(m/L)\mathbb Z\cap[-K,K]$ with weights $\vartheta^{W_m(t)}$, where $W_m$ is the walk generated by the scaled residues $mU_i/L<K$, the reflected residues $m(L-1-U_i)/L<K$, and their marks. The atom at the target has mass at most $1/(1+\min\{N_+,\lfloor KL/m\rfloor\})$, because the starts $0,\ldots,N_+$ have equal weights, where $N_+=\min_iU_i$ as in Appendix~\ref{sec:exact}. Since $\Prob(N_+<a)\le ma/L$, taking $a=\lfloor\sqrt{L/m}\rfloor$ shows that the expectation of this bound is at most $2\sqrt{m/L}$. Removing the atom changes the variance by at most $K^2$ times its mass. Each remaining atom at $t\ne0$ has the weight that $\vartheta^{W_m}$ takes on the grid cell between $t$ and the origin. Spreading it uniformly over that cell moves mass by at most $m/L$, which changes the variance by at most $2Km/L+(m/L)^2$, and produces the density proportional to $\vartheta^{W_m(t)}$ on $[-K_m,K_m]$, where $K_m=(m/L)\lfloor KL/m\rfloor\in(K-m/L,K]$. Each input falls in one of the two disjoint residue ranges with probability $K/m+O(1/L)$, so the scaled points converge jointly in distribution to independent unit-rate Poisson processes on $[0,K]$ with independent marks \citep{Res87}. For a marked configuration $\omega$ and $0<y\le K$, let $F(\omega,y)$ be the variance of the density proportional to $\vartheta^{W(t)}$ on $[-y,y]$. It is bounded by $K^2$, and it is jointly continuous at $(\omega,K)$ whenever the points of $\omega$ are distinct and none lies at $0$ or $\pm K$, because the normalizer is positive and the moments of order $0$, $1$ and $2$ of $\vartheta^{W}$ on $[-y,y]$ are continuous there. Poisson configurations have this property almost surely and $K_m\to K$, so the continuous mapping theorem and bounded convergence give $\E F(\omega_m,K_m)\to\E F(\omega,K)$ for the finite configurations $\omega_m$. With the two error terms above, whose expectations are at most $2K^2\sqrt{m/L}$ and $2Km/L+(m/L)^2$, this gives $m^2\E v_D^K\to c_K=\E\Var_{\mu_K}$, with $\mu_K$ the normalized restriction of $\mu$ to $[-K,K]$.

\emph{Removing the truncation.} For $K<K'$ the first step gives $m^2\E|v_D^{K'}-v_D^K|\le\epsilon_K+\epsilon_{K'}$. Both variances are bounded continuous functionals of the configuration in $[-K',K']$, so the second step also gives $\E|\Var_{\mu_{K'}}-\Var_{\mu_K}|\le\epsilon_K+\epsilon_{K'}$. Hence $c_K$ converges to a finite limit $c$, the bound $\limsup|m^2\E v_D-c_K|\le\epsilon_K$ gives $m^2\E v_D\to c$, and $\Var_{\mu_K}$ converges in mean. By the law of large numbers, $W(t)/|t|\to1-2\eta>0$ almost surely as $|t|\to\infty$. Then $\vartheta^{W(t)}$ decays exponentially, $\mu$ is almost surely a probability density with a finite second moment, and $\Var_{\mu_K}\to\Var_\mu$ almost surely. The limit in mean is therefore $\Var_\mu$, and $c=\E\Var_\mu=c(\eta)$.

\emph{Monotonicity.} Multiplying the inequality of Lemma~\ref{lem:lower} by $m^2$ and letting $m\to\infty$ gives $c(\eta_2)\ge c(\eta_1)$ for $0<\eta_1<\eta_2<1/2$, and $c(\eta)\ge1/2$ from $\eta_1=0$.
\end{proof}

\subsection{Numerical check}\label{sec:noise-numerics}

We simulated the finite model at $\varepsilon=1/4$ and $L=32m$ with 16{,}000 records per setting, and the limit experiment with 400{,}000 replicates per flip rate. Table~\ref{tab:label-noise} reports the ratio $\Pi_m^\eta/(\lambda_{\rm or}^2\E v_D/2)$, which Theorem~\ref{thm:noise} sends to one. The standard errors of the simulated ratios are at most $0.003$. The row $\eta=0$ is computed exactly from the finite sums of Appendix~\ref{sec:exact}. Changing the grid from $L=8m$ to $L=128m$ at $\eta=0.1$ and $m=256$ leaves the ratio at $0.9765$. The simulated values of $m^2\E v_D$ at $m=1024$ agree with the limit constants within two standard errors. The constants increase with the flip rate, as Proposition~\ref{prop:limit} requires, by a factor of about $87$ between $\eta=0$ and $\eta=0.3$.

\begin{table}[H]
\centering\small
\begin{tabular}{@{}rrrrrrrr@{}}
\toprule
 & & & \multicolumn{5}{c}{$\Pi_m^\eta/(\lambda_{\rm or}^2\E v_D/2)$ at $m=$}\\
\cmidrule(l){4-8}
$\eta$ & $c(\eta)$ & $m^2\E v_D$, $m=1024$ & 64 & 128 & 256 & 512 & 1024\\
\midrule
0    & $1/2$ & $0.4985$ & 0.959 & 0.978 & 0.989 & 0.994 & 0.997\\
0.05 & $1.036\pm0.002$ & $1.05\pm0.01$ & 0.941 & 0.967 & 0.983 & 0.991 & 0.996\\
0.10 & $1.968\pm0.004$ & $2.00\pm0.02$ & 0.919 & 0.956 & 0.977 & 0.988 & 0.994\\
0.20 & $7.65\pm0.02$   & $7.63\pm0.08$ & 0.864 & 0.919 & 0.955 & 0.977 & 0.988\\
0.30 & $43.4\pm0.1$    & $42.9\pm0.5$  & 0.792 & 0.845 & 0.906 & 0.948 & 0.972\\
\bottomrule
\end{tabular}
\caption{Label-noise check at $\varepsilon=1/4$ and $L=32m$. The second column is the limit constant of Proposition~\ref{prop:limit}, simulated for $\eta>0$ and exact for $\eta=0$. The third column is its finite-sample counterpart. The remaining columns are the ratio of the excess cost to the prediction of Theorem~\ref{thm:noise}. Entries with a $\pm$ sign are means with one standard error; the first row is exact.}
\label{tab:label-noise}
\end{table}

%% file: E_attainment.tex
\FloatBarrier
\section{Finite-precision and quantum attainment}\label{app:attainment}\label{sec:attainment}

We turn the statistical optimum into a learner by constructing a sampler, calibrating its multiplier and controlling finite precision. The construction is carried out first in exponent coordinates; verified quantum decoding then lets the learner reach the same benchmark on encoded inputs. Throughout, we retain the original training distribution and include every failure in the risk or information budget. Rational parameters are represented by binary numerators and denominators.

\subsection{Finite-bit sampling of the optimal law}\label{sec:attain-exponents}

We use rejection sampling \citep{Dev86} to avoid the normalizing sum. This requires efficient loss evaluation and a polynomial bound on the expected number of proposals.

\begin{lemma}[Finite-bit sampling]\label{lem:succinct-sampler}\label{lem:finite-bit-sampler}
For a consistent record of $m\ge1$ examples, its version arc can be found in $O(m^2)$ comparisons of $O(\log M)$-bit integers. Uniform proposals accepted with probability
\begin{equation}\label{eq:rejection-rule}
 p_D(a)=e^{-\lambda(g_D(a)-h_n)},\qquad h_n=\lfloor n^2/4\rfloor/(Ln),
\end{equation}
have law $Q_D^\lambda$ and need at most $2e(1+\lambda)$ proposals in expectation. For rational $\nu,\lambda,\Lambda$ with $0<\nu\le1/4$, $0\le\lambda\le\Lambda$ and $\Lambda\ge1$, a fair-coin implementation returns an equivariant law $\widetilde Q_D^\lambda$ with
\begin{equation}\label{eq:approx-sampler}
 \TV(\widetilde Q_D^\lambda,Q_D^\lambda)\le2\nu,\qquad
 \KL(\widetilde Q_D^\lambda\Vert P)\le\KL(Q_D^\lambda\Vert P)+2\nu(1+\lambda).
\end{equation}
Its expected time is polynomial in $\log M,\Lambda,\log(1/\nu)$ and the input bit lengths.
\end{lemma}
\begin{proof}
Testing the $2m$ breakpoints $z_i-L+1,z_i+1$ against all labels recovers the consistent interval. A consistent $\hat s$ and the residues $U_i=(z_i-\hat s)\bmod L$ give an arc starting at $\hat s-(L-1-\max U_i)$ with $n=L-\max U_i+\min U_i$ points. This deterministic intersection requires no independence assumption on the residues. The loss of each proposed action is then evaluated in rational arithmetic from \eqref{eq:posterior-risk} and its symmetries.

The bound on the rejection cost uses a neighborhood of a minimizer. For $\lambda>0$, the $2w+1$ actions within $w=\lfloor L/(1+\lambda)\rfloor$ of that minimizer have acceptance at least $e^{-1}$ by Lipschitz continuity, and the inequality $2\lfloor x\rfloor+1\ge x$ gives mean acceptance at least $1/[2e(1+\lambda)]$. At $\lambda=0$ every proposal is accepted.

For finite precision, we choose dyadic acceptances satisfying $(1-\nu)p_D(a)\le\widetilde p_D(a)\le p_D(a)$. After normalization, $1-\nu\le\widetilde Q/Q\le(1-\nu)^{-1}$, hence $\TV(\widetilde Q,Q)\le\nu$ and $\KL(\widetilde Q\Vert Q)\le2\nu$. Since $\log(Q/P)$ has range at most $\lambda$, the KL increase is at most $2\nu+\lambda\nu$. Both bounds are within \eqref{eq:approx-sampler}.

These acceptances are constructed with $B=\lceil2\Lambda\rceil+\lceil\log_2(16/\nu)\rceil$ bits and mesh $u_0=2^{-B}\le\nu e^{-\Lambda}/16$. For $x=\lambda(g_D(a)-h_n)$, take the least $j$ with $2^j\ge\max(1,\Lambda)$ and enclose $e^{-x/2^j}$ by consecutive alternating Taylor sums through odd degree at least $B+j+6$. Repeated squaring then recovers the required scale.

Round the enclosure outward on mesh $h=2^{-(B+j+6)}$, clip it to $[0,1]$, and square and round outward $j$ times. Starting from width at most $3h$, each step gives at most $2w+2h$, so the final width is below $5\cdot2^jh<u_0$. Rounding the lower endpoint down to mesh $u_0$ gives error below $2u_0\le\nu e^{-x}$. All degrees and bit lengths are polynomial. Each dyadic acceptance is realized exactly with $B$ fair bits, and exactly uniform proposals are drawn by binary rejection. Finite precision therefore changes only the acceptance probabilities, and the expected number of proposals is at most $2e(1+\lambda)/(1-\nu)$.
\end{proof}

\subsection{Calibration from independent synthetic data}\label{sec:calibration}

Rotation symmetry allows the multiplier to be calibrated on synthetic records labeled by $c_0$, independently of the unknown target's training record. The learner generates fresh data at each query to avoid adaptive reuse \citep{RZ16}.

\begin{theorem}[Efficient attainment]\label{thm:efficient-attainment}
For rational tolerances $0<\varepsilon\le1/4$ and $\zeta>0$, with $m\varepsilon\ge8$, set
$\Lambda=2/\varepsilon$ and $u=\min\{\varepsilon/16,\zeta/[16(\Lambda+1)]\}$.
A learner using exactly $m$ exponent examples returns a succinct sampler with
\begin{equation}\label{eq:attainment}
 R_s(Q)\le\varepsilon-3u/4,\qquad
 K_s(Q)\le\mathcal C_m(\varepsilon)+\zeta
\end{equation}
at every target. Training and each draw take expected time polynomial in $\log M,m,1/\varepsilon,1/\zeta$ and input bit lengths.
\end{theorem}

The risk margin $u$ is allocated between sampling precision and calibration failure by the choices in Table~\ref{tab:calibration-parameters}, with domain bit length $b_M=\lceil\log_2M\rceil$.

\begin{table}[H]
\centering\small
\begin{tabular}{@{}ll@{}}
\toprule
Purpose & Choice\\
\midrule
Sampling precision & $\nu=u/16$\\[3pt]
Maximum calibration queries & $T=\lceil\log_2(\Lambda/u)\rceil+2$\\[3pt]
Calibration failure budget & $\delta_{\rm cal}=\min\{u/8,\zeta/[8(b_M+1)]\}$\\[3pt]
Confidence parameter & $k_{\rm cal}=\lceil\log_2(2T/\delta_{\rm cal})\rceil$\\[3pt]
Fresh records per query & $N_{\rm cal}=\lceil2k_{\rm cal}/u^2\rceil$\\
\bottomrule
\end{tabular}
\caption{Calibration parameters in Theorem~\ref{thm:efficient-attainment}.}
\label{tab:calibration-parameters}
\end{table}

The multiplier is then calibrated by bisection:

\begin{enumerate}
\item Bisect $[0,\Lambda]$, seeking risk $r_*=\varepsilon-4u$.
\item At each queried multiplier, generate $N_{\rm cal}$ independent records of $m$ uniform exponents labeled by $c_0$, draw one finite-bit Gibbs action per record, and average $r_0(a)$.
\item Stop when the estimate is within $2u$ of $r_*$. Otherwise retain the right half when the estimate is larger and the left half when it is smaller. Also stop at the midpoint once the bracket has width at most $u$, which happens within $T$ queries.
\item Apply the resulting multiplier $\widehat\lambda$ to the actual training arc and return its sampler.
\end{enumerate}

\begin{table}[htbp]
\centering\small
\begin{tabular}{@{}p{0.33\linewidth}p{0.28\linewidth}p{0.31\linewidth}@{}}
\toprule
Source of error & Risk accounting & Excess-KL accounting\\
\midrule
Accurate calibration & Leaves margin $u$ & At most $7\Lambda u$\\[3pt]
Finite-bit sampling & Adds at most $2\nu$ & Adds at most $2\nu(1+\Lambda)$\\[3pt]
Calibration failure, probability $\delta_{\rm cal}$ & Adds at most $\delta_{\rm cal}$ & Adds at most $\delta_{\rm cal}\log M$\\[3pt]
Encoded training and prediction failures & Adds at most $p_{\rm tr}+p_{\rm te}$ & Does not increase expected KL\\
\bottomrule
\end{tabular}
\caption{Error budget for the learner. For encoded inputs, $p_{\rm tr}=p_{\rm te}=u/8$. Costs average over all stated randomness.}
\label{tab:budget}
\end{table}

\begin{proof}
The initial interval brackets the desired risk. For the ideal equalizer, $R_m=\mathcal V_m'$ and $K_m=\mathcal V_m-\lambda R_m$. By \eqref{eq:VX-derivative} and \eqref{eq:minimax-risk-secant}, $R_m(0)=1/2$, $-1/4\le R_m'<0$ and
\[
 R_m(\Lambda)\le\varepsilon[\log2+3/(m\varepsilon)^2]
       <3\varepsilon/4\le r_*.
\]
The estimates used to retain each half of this bracket have finite-bit bias at most $2\nu=u/8$ at each query, and conditional Hoeffding bounds \citep{Hoe63} give sampling error at most $u/2$ except with probability $2e^{-N_{\rm cal}u^2/2}\le\delta_{\rm cal}/T$. With probability at least $1-\delta_{\rm cal}$, every estimate is therefore within $u$ of ideal risk; we call this event $G$.

On $G$, every bracket contains the root, and the stopping rules combined with $|R_m'|\le1/4$ give
\begin{equation}\label{eq:calibration-output}
 \varepsilon-7u\le R_m(\widehat\lambda)\le\varepsilon-u.
\end{equation}
By weak duality, $K_m(\widehat\lambda)\le\mathcal C_m(\varepsilon)+7\Lambda u$. Since calibration is independent of training, the errors in Table~\ref{tab:budget} may be added:
\begin{align*}
 R_s&\le\varepsilon-u+2\nu+\delta_{\rm cal}\le\varepsilon-3u/4,\\
 K_s&\le\mathcal C_m+7\Lambda u+2\nu(1+\Lambda)+\delta_{\rm cal}\log M
 \le\mathcal C_m+(7/16+1/16+1/8)\zeta.
\end{align*}
The learner uses at most $TN_{\rm cal}$ synthetic records even on $G^c$, which proves the runtime bound.
\end{proof}

\subsection{Verified decoding of encoded inputs}\label{sec:dlp}\label{sec:shor-block}

The learner is now applied to examples $(g^z\bmod p,c_s(z))$ with uniform $z$, prime $p\ge5$ and public primitive root $g$; we set $M=p-1$, $L=M/2$ and $b=\lceil\log_2p\rceil$. The encoding preserves the statistical benchmark. Verified discrete-logarithm decoding \citep{Sho97,NC10} recovers the coordinates; it combines two Fourier frequencies so that neither needs to be individually invertible modulo $M$.

\begin{lemma}[Verified two-run block]\label{lem:shor-block}
Put $N_q=2^b$ and
$F_{N_q}(v)=\sin^2(\pi v)/[N_q^2\sin^2(\pi v/N_q)]$, extended continuously at multiples of $N_q$. For $x=g^z$, prepare uniform coherent $a_1,a_2\in\{0,\ldots,N_q-1\}$, compute $g^{a_1}x^{-a_2}$, apply the same Fourier transform to both exponent registers, and measure $(k_1,k_2)$. Round $\ell_i=\lfloor k_iM/N_q+1/2\rfloor\pmod M$.

The outcome law is a mixture over uniform $j\in\mathbb Z_M$ of independent kernels $F_{N_q}(k_1-N_qj/M)$ and $F_{N_q}(k_2+N_qzj/M)$. Conditional on $j$, both roundings are correct with probability at least $(4/\pi^2)^2$.

Use two independent runs to form $\ell_1w+\ell_2\equiv\ell_1'w+\ell_2'\equiv0\pmod M$. Accept only if $\gcd(\ell_1,\ell_1',M)=1$, there is a common solution, and $g^w\equiv x\pmod p$. The block returns $z$ or failure, never a wrong exponent, with success probability at least
\begin{equation}\label{eq:shor-success}
 s_0=\left(\frac4{\pi^2}\right)^4\prod_{q\mid M,\ q\text{ prime}}(1-q^{-2})
 >\left(\frac4{\pi^2}\right)^4\frac6{\pi^2}>\frac1{61}.
\end{equation}
A run uses two modular exponentiations and two Fourier transforms, with polynomial cost; Shor's gate-array construction uses $O(b^3)$ gates.
\end{lemma}
\begin{proof}
Expand the constraint $a_1-za_2\equiv h\pmod M$ in group characters. Summing over the group register removes the cross terms by orthogonality and leaves the stated uniform mixture of two Fourier kernels, and Parseval's identity over each exponent register normalizes its kernel. At the nearest integer, $|v|\le1/2$ and therefore $F_{N_q}(v)\ge[\sin(\pi v)/(\pi v)]^2\ge4/\pi^2$. Since $M<N_q$, rescaling and rounding recovers the frequency.

For two independent runs, the Chinese remainder theorem gives $\Prob(\gcd(j,j',M)=1)=\prod_{q\mid M}(1-q^{-2})>6/\pi^2$, and multiplying by the four rounding guarantees proves \eqref{eq:shor-success}. The extended Euclidean algorithm gives $\alpha\ell_1+\beta\ell_1'\equiv1\pmod M$, so the only candidate is $w\equiv-(\alpha\ell_2+\beta\ell_2')$. The block tests both congruences and accepts the candidate only after exact modular verification. These classical steps have polynomial bit complexity.
\end{proof}

\begin{lemma}[Inexact gates]\label{lem:inexact-gates}\label{cor:clifford-t-floor}
Suppose that, in each run, the operator-norm errors of the complete coherent gates, each measured with its controls and up to a global phase, sum to at most $\eta_{\rm g}$. Then each run's record law is within $\eta_{\rm g}$ of ideal in total variation, the block of Lemma~\ref{lem:shor-block} still never returns a wrong exponent, and it succeeds with probability at least $s_0-2\eta_{\rm g}$. For $\eta_{\rm g}=2^{-11}$ this exceeds $1/65$.
\end{lemma}
\begin{proof}
Exact verification excludes a wrong accepted exponent whatever the record law, and a total-variation error $\eta_{\rm g}$ in each of the two runs lowers the success probability by at most $2\eta_{\rm g}$. It remains to bound the record law. The error of each complete coherent gate is measured with its controls, because the global phase of an uncontrolled subroutine cannot be discarded when its control later interferes.

Measurement, reset and feed-forward are included through deferred measurement \citep{NC10}: each outcome is stored in an ancilla, and reset is performed by swapping with a fresh zero ancilla. Phases on these stored histories commute with later controls and leave the record law unchanged, because the histories are never recombined. After these unobservable phases are aligned, the gate errors telescope and bound the distance between the ideal and implemented state vectors by $\eta_{\rm g}$, which bounds the total variation of the record law. The numerical claim is $(4/\pi^2)^4(6/\pi^2)-2^{-10}>1/65$.
\end{proof}

Standard compilation into a fixed universal set such as Clifford+T adds polynomial overhead \citep{NC10}, beyond the ideal $O(b^3)$ gate count. The budget $\eta_{\rm g}$ covers both transforms and any inexact arithmetic rotations.

\subsection{Operational risk with decoding failures}\label{sec:quantum-attain}

The quantum learner retains failed records and is coupled to the exponent-coordinate learner, so input-dependent decoding success never changes the training distribution.

We call an instance valid if $p\ge5$ is prime and $g$ is a primitive root modulo $p$. For a returned law $Q_D$, the operational risk $R_{\rm oper}(Q_D,s)$ is the probability that the learner's output label differs from $c_s(z)$ for a uniform test exponent $z$ presented as $g^z\bmod p$. It averages over the draw $a\sim Q_D$ and the test-decoding coins, and the learner outputs a fixed label when test decoding fails. Expectations cover the record, the calibration coins and the training-decoding coins.

\begin{theorem}[Quantum attainment]\label{thm:quantum-attainment}
For valid instances and the tolerances of Theorem~\ref{thm:efficient-attainment}, a uniform quantum learner using exactly $m$ classical examples returns a law satisfying, at every target,
\[
 R_s(Q)\le\varepsilon,\qquad
 \E R_{\rm oper}(Q_D,s)\le\varepsilon,\qquad
 \E\KL(Q_D\Vert\Unif(\mathbb Z_M))\le\mathcal C_m(\varepsilon)+\zeta.
\]
Training and each prediction take expected time polynomial in $b,m,1/\varepsilon,1/\zeta$ and input bit lengths. No hardness assumption is used for attainment.
\end{theorem}

\begin{proof}
We set $p_{\rm tr}=p_{\rm te}=u/8$ and choose $c=61$ for ideal gates or $c=65$ for gates within the budget of Lemma~\ref{lem:inexact-gates} with $\eta_{\rm g}\le2^{-11}$. The learner uses $\lceil c\log(m/p_{\rm tr})\rceil$ independent blocks per training input and $\lceil c\log(1/p_{\rm te})\rceil$ per test input, with logarithms rounded upward by certified bounds; the integer-computable alternatives $c\lceil\log_2(m/p_{\rm tr})\rceil$ and $c\lceil\log_2(1/p_{\rm te})\rceil$ also suffice. It returns $P$ on any training failure and the law of the exponent learner otherwise. It then draws $a$ from the returned law and evaluates $c_a$ on the decoded test input, using a fixed label on complete test failure.

A block fails with probability at most $e^{-1/c}$, which gives the bounds $p_{\rm tr}$ and $p_{\rm te}$ conditional on every input and record. The quantum learner and the exponent learner are coupled through the same data and calibration coins. Their laws agree on training success, and on failure the implemented law has zero KL, so failures cannot increase the expected KL. The proper risk is at most $\varepsilon-3u/4+p_{\rm tr}/2$, because the uniform law has risk $1/2$, and the operational risk is at most $\varepsilon-3u/4+p_{\rm tr}+p_{\rm te}=\varepsilon-u/2$. The bounded block counts establish runtime without conditioning on successful decoding.
\end{proof}

\begin{corollary}[Gap, risk and cost of the quantum learner]\label{cor:quantum-gap}
The law returned in Theorem~\ref{thm:quantum-attainment} satisfies, at every target,
\[
 \begin{gathered}
 |\overline G_s(Q)-\overline G_s(Q^*)|\le\sqrt{2\zeta}+\frac u8,\qquad
 0\le\varepsilon-R_s(Q)\le\frac\zeta{\lambda_m}+\frac u8,\\
 \mathcal C_m(\varepsilon)-\frac\zeta{100}\le\E\KL(Q_D\Vert P)\le\mathcal C_m(\varepsilon)+\zeta,
 \end{gathered}
\]
where $\overline G_s$ and $R_s$ are the expected signed gap and the risk of the returned law in exponent coordinates, and $u\le\zeta/16$. Its expected operational risk differs from $R_s(Q)$ by at most $u/8$.
\end{corollary}
\begin{proof}
The exponent learner of Theorem~\ref{thm:efficient-attainment} selects an equivariant law with coins that are independent of the record and the target, so Proposition~\ref{prop:stability} applies to it. The quantum learner returns the same law unless training decoding fails, which has probability at most $p_{\rm tr}=u/8$ conditional on every record, and then returns $P$. The gap integrand lies in $[-1,1]$ and vanishes for $P$, because exactly half of the thresholds label any given input positively; the risk of $P$ is $1/2$. Replacing the law on the failure event therefore changes the expected gap and the risk by at most $u/8$. A test-decoding failure has probability at most $p_{\rm te}=u/8$.

For the cost, the expected cost of the exponent learner is the same at every target by equivariance, and the learner satisfies the risk constraint, so this common value is at least $\mathcal C_m(\varepsilon)$. Every law it returns has cost at most $\Lambda+2\nu(1+\Lambda)$, by \eqref{eq:approx-sampler} and $\KL(Q_D^\lambda\Vert P)=-\lambda\E_{Q_D^\lambda}g_D-\log Z_D(\lambda)\le\lambda$. Returning $P$ on the failure event therefore lowers the expected cost by at most $(u/8)(1+\Lambda)(1+2\nu)\le\zeta/100$, because $u(1+\Lambda)\le\zeta/16$ and $\nu=u/16$.
\end{proof}

For a concrete learning schedule, we take $m=b^2$, $\varepsilon=1/b$ and $\zeta=b^{-8}$. Since $L\ge2^{b-2}$, the hypotheses of Theorem~\ref{thm:quantum-attainment} hold for $b\ge8$ and those of Theorem~\ref{thm:sharp-explicit} for $b\ge11$. The explicit bound gives
$\E\KL(Q_D\Vert P)\le\kappa_{p-1}(1/b)+(1+o(1))/(4b^2)$
uniformly over valid instances. The tolerance thus stays smaller than the leading penalty. Since $\zeta=m^{-4}$, Corollary~\ref{cor:quantum-gap} and Theorem~\ref{mthm:sharp-generalization} give $\overline G_s(Q)\sim1/(2b^3)$ and $R_s(Q)\sim1/b$; the stability term $\sqrt{2\zeta}$ is a fraction $2\sqrt2/b$ of the leading gap. The bijection transfers the benchmark to encoded inputs as a lower bound on the worst-target cost of every proper learner that meets the risk budget at every target. For the learner constructed here, Theorem~\ref{thm:quantum-attainment} and Corollary~\ref{cor:quantum-gap} give $\mathcal C_m(\varepsilon)-\zeta/100\le\E\KL(Q_D\Vert P)\le\mathcal C_m(\varepsilon)+\zeta$ at every target, so along this schedule its excess cost over $\kappa_{p-1}(1/b)$ is asymptotic to $1/(4b^2)$ at every target.

\subsection{The inherited classical learning obstruction}\label{sec:classical-side}

For the classical comparison, we use the learning reduction of \citet{LAT21}, based on the hard-core predicate of \citet{BM84}, which establishes hardness of learning and not only of evaluation \citep{HB21}. 
\begin{assumption}[Average-case discrete-logarithm hardness]\label{ass:dlp}
Fix a uniform polynomial-time generator of valid $b$-bit instances $(p,g)$. Every uniform randomized classical polynomial-time inverter succeeds only negligibly often, averaged over generated instances, a uniform group element and its own coins.
\end{assumption}

\begin{proposition}[Inherited classical obstruction]\label{prop:classical}
Under Assumption~\ref{ass:dlp}, every uniform classical learner with polynomial training and prediction time and polynomially many examples has risk at least $1/2-\negl(b)$, averaged over instances, uniform targets, records and learner randomness. The learner may be improper, and the negligible bound may depend on it.
\end{proposition}
\begin{proof}
The reduction is applied by sampling a target $S'$ and synthetic labeled examples, and then shifting a learned predictor by $x\mapsto xg^{S'-1}$. This preserves its advantage as a predictor of the half predicate $\mathbf1\{\log_gx\in\{1,\ldots,L\}\}$, which is the concept $c_1$. Advantage means success probability minus $1/2$ over a uniform group element. For average advantage $\gamma>0$, joint mass at least $\gamma$ lies on instance--predictor pairs with advantage at least $\gamma/2$. By the uniform oracle hard-core reduction \citep{BM84,LAT21}, advantage $\delta$ permits inversion with nonnegligible success in time polynomial in $b,1/\delta$ and predictor evaluation time. Taking an inverse-polynomial lower bound on $\gamma/2$, capping runtime and verifying the returned exponent contradict the assumed negligible inversion probability. This averaging step gives the expected-risk formulation.
\end{proof}

The quantum learner therefore attains the statistical benchmark to any prescribed tolerance on encoded inputs, where efficient classical learners do no better than chance under Assumption~\ref{ass:dlp}.

%% file: F_gatelevel.tex
\FloatBarrier
\section{Numerical evaluation and implementation}\label{app:emp}\label{sec:empirical}

We evaluate the construction in stages: the finite information benchmark, learning from fresh records, and the calibrated learner with decoding. All computations are classical, and each result is identified as an exact evaluation, a sampled estimate or a success-law model. Noise in this appendix means simulated gate and readout noise; the labels are noiseless throughout.

\input{G_numerics}

\subsection{Information gain over the midpoint}\label{sec:emp-learning}

We compare the optimal Gibbs law, calibrated noisy midpoint, version-space median and uniform law on shared full training records. Each of three configurations uses 200,000 independent records and one fresh test input per record, shared by the four learners, giving 600,000 records and 2.4 million predictions. Sharing random numbers permits paired comparisons. The comparison is made in exponent coordinates, and the Gibbs and midpoint laws are calibrated by finite-domain sums at the same expected risk. Table~\ref{tab:fresh-learning} reports test error and expected information saving.

\begin{table}[htbp]
\centering\small
\begin{tabular}{@{}rcccc@{}}
\toprule
$(2L,m)$ & \shortstack{Expected\\risk (\%)} & \shortstack{Fresh-test error (\%)\\pointwise 95\% interval} & \shortstack{Finite optimum\\KL (nats)} & \shortstack{Midpoint minus\\optimum (nats)}\\
\midrule
$(130,32)$ & 25.00 & $25.02\ [24.83,25.21]$ & 0.41100835 & $7.4197\times10^{-5}$\\
$(2048,64)$ & 12.50 & $12.54\ [12.40,12.69]$ & 1.08319173 & $1.0176\times10^{-4}$\\
$(2048,256)$ & 6.25 & $6.25\ [6.14,6.35]$ & 1.77348640 & $1.5444\times10^{-5}$\\
\bottomrule
\end{tabular}
\caption{Finite-model comparisons with 200,000 training records per row, shared by the four learners. Test-error intervals are Clopper--Pearson intervals for the sampled errors; both cost columns are finite-sum numerical expectations.}
\label{tab:fresh-learning}
\end{table}

The optimum saves $0.0180\%$, $0.00939\%$ and $0.000871\%$ of the midpoint's cost, and the paired sampled differences are positive in all three configurations after a three-comparison Bonferroni adjustment. All twelve pointwise fresh-test intervals contain their model expectations, as do 42 of the 48 correlated 95\% intervals for sample means. The exact optimum thus certifies the calibrated midpoint to within $0.02\%$ of the optimal cost at these sizes.

\subsection{Calibration at coarse and fine precision}\label{sec:emp-e2e}\label{sec:num-resolving}

The information penalty sets the scale of the implementation test: a coarse tolerance tests the composition of the algorithm's components, and a fine tolerance resolves the excess cost. Table~\ref{tab:learner-experiments} lists the two experiments, both with $m=32$ and $\varepsilon=1/4$.

\begin{table}[htbp]
\centering\small
\begin{tabular}{@{}p{0.19\linewidth}p{0.35\linewidth}p{0.40\linewidth}@{}}
\toprule
 & Direct circuit experiment & Fine information experiment\tabularnewline
\midrule
\raggedright Domain & \raggedright $p=11,47,131$ & \raggedright $p=131$, $L=65$\tabularnewline
\raggedright KL tolerance & \raggedright $\zeta=1/4$ & \raggedright $\zeta=1/4096$\tabularnewline
\raggedright Decoding & \raggedright Simulated circuit execution & \raggedright Sampling precomputed outcome laws\tabularnewline
\raggedright Calibration estimator & \raggedright Loss of a sampled Gibbs action per synthetic record & \raggedright Gibbs-averaged loss per synthetic record\tabularnewline
\raggedright Evidence & \raggedright Six noiseless and twelve noisy configurations & \raggedright Ten calibrations, 80,000 trials\tabularnewline
\raggedright Purpose & \raggedright Composition of calibration, sampling and decoding within a coarse budget & \raggedright Resolution of the penalty above the known-target cost\tabularnewline
\bottomrule
\end{tabular}
\caption{Two experiments with the learner implementation. The fine experiment calibrates with Gibbs-averaged losses, as described below.}
\label{tab:learner-experiments}
\end{table}

We compare the sampled results with reference calculations. Conditional on the realized calibrations, all six noiseless finite-sum references meet their risk and KL budgets. For the twelve cells with gate noise, the reference, the model standard errors and the test-failure term of the conditional risk use a lower bound on decoder success.

The direct study has 49,252 trials across eighteen configurations. Its 95\% Gaussian-reference bands are formed from the sample mean and 1.96 model standard errors, conditional on the cached calibrations. Conditional-risk upper endpoints lie below budget in sixteen cells and KL endpoints in all eighteen; the two other risk cells have one $p=131$ trial each. Eleven cells with at least thirty trials meet both comparisons. The bands contain their model references in all eighteen cells for the conditional risk and in seventeen for the KL.

We evaluate the realized errors separately with Clopper--Pearson intervals. Seventeen of the eighteen intervals contain their model means, and two lie entirely below $1/4$, both at noiseless $p=47$. In the remaining cell, the noiseless $p=11$ two-run cell, the realized error is $0.26014\,[0.25003,0.27044]$ in 7200 trials, against the model mean $0.24313$. An always-correct decoder with the same classical seeds reproduces these counts exactly, so the deviation arises in the classical trial randomness, not in decoding, and 144,000 further trials of the same classical loop under fresh seeds give $0.2431$, in agreement with the model mean.

In three further cells a sampled statistic differs from its reference: the two-run KL band at $p=131$ with noise $10^{-5}$ lies below its model mean, the conditional-risk mean of the noiseless $p=131$ enumeration cell lies above the central 95\% range of a 4000-replicate reference, and the sample-variance KL band of the $p=47$ enumeration cell with noise $10^{-5}$ lies above its reference. Each meets its KL budget. Throughout these comparisons the tolerance is much larger than $\Pi_m$, which the fine experiment resolves.

The benchmark values of the fine experiment are $\mathcal C_m=0.41100835$, $\kappa_M=0.40838437$ and $\Pi_m=0.00262398$ nats. The sample mean is $\widehat K=0.411018\,[0.410995,0.411041]$, or normalized excess $(\widehat K-\kappa_M)/\Pi_m=1.004\,[0.995,1.012]$, with 95\% normal intervals conditional on the ten realized calibrations. Given these calibrations, the exact expected cost of the learner is $0.411023$ nats, a normalized excess of $1.006$, inside the sampled interval. The calibrated midpoint's normalized cost at this instance is $1.028$ (Table~\ref{tab:fresh-learning}), outside it.

This precision is obtained by averaging exact Gibbs-conditional risks over $2^{25}$ synthetic records per query, in place of the sampled Gibbs-action losses and the $1.95\times10^{13}$ records per query of the Hoeffding budget in Theorem~\ref{thm:efficient-attainment}. All ten calibrations return $\widehat\lambda=3707/1024$, and every realized query error is below $0.546u$, so every estimate lies within the margin $u$ used by the calibration analysis, as verified against exact risks.

For decoding, we sample precomputed outcome distributions, taken from Aer statevectors for nine inputs and from the closed form for 121. Conditional on the ten realized calibration outputs, evaluating every target by finite sums gives worst-target risk $0.2499958$, below the budget $0.2499992$. This calculation includes the complete record and decoding-success law, including failures. The sampled conditional risk is $0.249996\,[0.249981,0.250012]$ and the realized risk is $0.2509\,[0.2479,0.2539]$, with a Clopper--Pearson interval for the latter; both intervals contain the exact value. The experiment therefore resolves the information penalty at this instance with a 95\% interval of half-width below one percent.

Saved pool ranges, learner allocations and outcome reuse show no overlap between samples. Decoding succeeds on all but two training records in the entire study. The six $p=131$ cells of the direct study have 28 trials in total.

\subsection{Decoder validation}\label{sec:emp-circuits}\label{sec:emp-correct}

The decoder is implemented with Beauregard's modular arithmetic \citep{Bea03}, Draper's Fourier-space addition \citep{Dra00}, and the semiclassical transform \citep{GN96}. It uses $2b+3$ qubits in the semiclassical layout or $4b+2$ when two exponent registers are retained, and each controlled multiplication is compiled separately to $\{\texttt{cx},\texttt{rz},\texttt{sx},\texttt{x}\}$. The main circuit and noise simulations use exact rotations; Ross--Selinger synthesis \citep{RS16} is counted separately at total rotation error at most $2^{-11}$ per run, which preserves the $1/65$ block guarantee in Appendix~\ref{app:attainment}. Table~\ref{tab:validation} lists the checks against the closed-form law.

\begin{table}[htbp]
\centering\small
\begin{tabular}{@{}p{0.46\linewidth}p{0.49\linewidth}@{}}
\toprule
Check & Coverage and result\tabularnewline
\midrule
\raggedright Exact two-register outcome laws & \raggedright 34 laws through $p=47$ (26 qubits); maximum TV discrepancy $2.8\times10^{-14}$\tabularnewline
\raggedright Semiclassical branch enumeration & \raggedright Same inputs; maximum TV discrepancy $2.8\times10^{-14}$\tabularnewline
\raggedright Independent PennyLane implementation & \raggedright All inputs at $p=11,23$; maximum discrepancy after seven-gate decomposition $4.1\times10^{-12}$\tabularnewline
\raggedright Noiseless Aer sampling & \raggedright 34,980 shots through $p=131$, plus 100,000 at $p=11$; no wrong verified exponent\tabularnewline
\raggedright Logical-block random-state checks & \raggedright 501 blocks through $p=1019$; maximum residual $5.0\times10^{-14}$\tabularnewline
\bottomrule
\end{tabular}
\caption{Implementation checks against the closed-form law. The no-wrong-exponent property follows from exact modular verification.}
\label{tab:validation}
\end{table}

The exact success lies within the sampled 95\% interval in 62 of 63 comparisons; the remaining one is an enumeration decoder at one $p=107$ input, $0.620\,[0.562,0.675]$ against exact $0.685$. Four additional shots at $p=1019$ confirm execution at that size. Enumerating the two-run law for every input of all 307 primes $5\le p<2^{11}$ gives minimum block success about $0.221$, with truncation error below $2\times10^{-7}$, far above the uniform guarantee $1/61$ of Lemma~\ref{lem:shor-block}.

PennyLane discrepancies are measured as half-$\ell_1$ differences before renormalization. At $p=23$, fixed-gate runs use a cached circuit prefix.

\subsection{Circuit resources and local noise}\label{sec:emp-resources}\label{sec:emp-noise}

The Fourier-arithmetic implementation uses $\Theta(b^4)$ CX gates and $O(b^3)$ depth. Other arithmetic choices, such as ripple-carry addition \citep{Cucc04}, change gate and ancilla costs. Resources were counted for twelve primes through $4079$ at representative inputs, and Table~\ref{tab:gate-resources} reports counts.

\begin{table}[htbp]
\centering\small
\begin{tabular}{@{}rrrrr@{}}
\toprule
Prime $p$ & Semiclassical qubits & CX gates & Depth & Synthesized T count\\
\midrule
11 & 11 & 11,734 & 17,225 & $7.72\times10^5$\\
47 & 15 & 44,190 & 53,612 & $3.71\times10^6$\\
131 & 19 & 119,940 & 124,854 & $1.15\times10^7$\\
4079 & 27 & 515,844 & 422,518 & $5.84\times10^7$\\
\bottomrule
\end{tabular}
\caption{Representative logical circuit counts for one run of the implementation. CX and depth use the exact-transform basis circuit; T counts price rotation synthesis separately.}
\label{tab:gate-resources}
\end{table}

\begin{figure}[htbp]
\centering
\includegraphics[width=\linewidth]{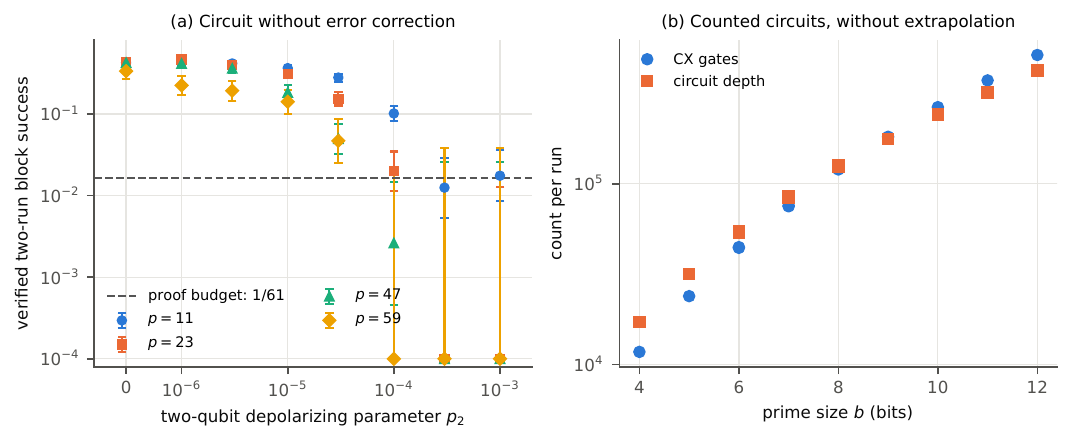}
\caption{Performance of the decoder under local noise, and its circuit size. (a) Sampled verified-block success under depolarizing gates and readout flips, with marginal Wilson 95\% intervals. Zero estimates and lower interval limits are displayed at $10^{-4}$ on the logarithmic axis. (b) Gate and depth counts through 12-bit primes.}
\label{fig:floor}
\end{figure}

Local-noise sensitivity is assessed by placing depolarization after every basis gate, with $p_1=p_2/10$, independent readout flips of probability $p_2$, and ideal resets. Depolarization, a standard noise model in simulations of quantum learning \citep{KR24}, applies a uniformly random $k$-qubit Pauli, including identity, with probability $p_k$. We simulate one noiseless worst input per prime $p=11,23,47,59$ at $p_2\in\{0,10^{-6},3\times10^{-6},10^{-5},3\times10^{-5},10^{-4},3\times10^{-4},10^{-3}\}$. Exposure is summarized by $n_{\rm ev}=p_2(N_{\rm cx}+N_{1q}/10+N_{\rm meas})$, where the counts run over potential channel locations, including conditional rotations that may not execute. This upper-bounds expected executed channel events; nonidentity Pauli draws occur with probabilities $3p_1/4$ and $15p_2/16$. We fit block success by
\[
 s_2=s_{\rm dep}+(s_{\rm nl}-s_{\rm dep})e^{-2c_{\rm dec}n_{\rm ev}},
\]
with exact noiseless success $s_{\rm nl}$ and success $s_{\rm dep}$ for uniform random measurement outcomes. The fitted coefficient measures the decay above this floor. The fits use binomial likelihood, and the intervals for sampled success in Figure~\ref{fig:floor} are marginal Wilson intervals \citep{Wil27}. Table~\ref{tab:noise} reports the fitted crossings of the $1/61$ budget. Two-run blocks are formed from disjoint outcomes within saved chunks; at $p=47,59$, each 25-run chunk supplies twelve blocks and leaves one run unused.

\begin{table}[ht]
\centering\small
\begin{tabular}{@{}rcc@{}}
\toprule
Prime & Fitted crossing of block success $1/61$ & 95\% profile interval\\
\midrule
11 & $2.4\times10^{-4}$ & $[2.2,2.8]\times10^{-4}$\\
23 & $1.0\times10^{-4}$ & $[0.9,1.1]\times10^{-4}$\\
47 & $4.3\times10^{-5}$ & $[3.7,5.1]\times10^{-5}$\\
59 & $3.9\times10^{-5}$ & $[3.0,5.1]\times10^{-5}$\\
\bottomrule
\end{tabular}
\caption{Noise tolerance of the two-run implementation without error correction: the depolarizing parameter $p_2$ at which the fitted block success crosses $1/61$, the value used by the block counts of Theorem~\ref{thm:quantum-attainment}. Profile-likelihood intervals use the stated decay and independent-binomial model. Marginal Wilson intervals lie above $1/61$ at noise rate $3\times10^{-5}$ and below it at $3\times10^{-4}$ for $p=23$, and above it at $3\times10^{-5}$ and below it at $10^{-4}$ for $p=47$.}
\label{tab:noise}
\end{table}

Pearson goodness-of-fit $P$-values range from $0.115$ to $0.659$ for the four two-run decay fits; a separate single-run fit at $p=59$ gives $0.024$.

The noise model consists of the depolarizing and readout channels above, with ideal resets. At seven settings of the main sweep, native Aer and sampled-Pauli outputs were compared using three decoders on shared outcomes. Of 21 two-proportion comparisons, 20 have $|z|\le1.96$ and one has $z=2.30$ (single-run Shor at $p=11$, $p_2=3\times10^{-5}$: 121/400 versus 394/1600); none rejects after Bonferroni correction over the 21 tests. Gate synthesis was counted across the resource grid and simulated for an arithmetic block at $p=11$.

These results show agreement of the implemented decoder with its proved outcome law and quantify its tolerance to local noise. The logical counts of Table~\ref{tab:gate-resources} are the inputs to physical resource estimates, which also depend on the error-correcting code, routing and non-Clifford-state supply \citep{BK05,CTV17,GE21,EG25}.

\FloatBarrier

%% file: G_numerics.tex
\subsection{Verification of the finite benchmark}\label{app:numerics}\label{sec:num-verifier}\label{sec:num-repro}

Independent enumeration on small instances verifies posterior losses, arc laws, moments and frontier values without using their closed forms, and Blahut--Arimoto optimization \citep{Bla72,Ari72} checks the direct and remote optima. We also compare finite penalty bounds, explicit constants, localized divergence, record-risk quantiles and fixed-target information. The optimizer's expected training loss on finite grids is evaluated by exact sums over the extreme residues and the arc size, which agree with enumeration of every record on small cycles; these sums give the gap ratios quoted in Section~\ref{sec:localized-generalization}. These finite calculations agree with the closed forms and bounds at every tested setting.

Further checks cover the ordering of the two multipliers and the dispersion relation of Corollary~\ref{cor:dispersion}. For independently flipped labels, Appendix~\ref{sec:noise-numerics} reports a separate simulation. Parameter settings, seeds and interval methods accompany the numerical data.